\documentclass[journal,twoside,web]{ieeecolor}
\usepackage{tmi}
\usepackage{cite}
\usepackage{amsmath,amssymb,amsfonts}
\usepackage{algorithm}
\usepackage{algorithmic}
\usepackage{graphicx}
\usepackage{booktabs}
\newtheorem{theorem}{Theorem}
\makeatletter
\let\simulationOriginalCaption\@makecaption
\long\def\@makecaption#1#2{%
  \ifx\@captype\@IEEEtablestring
    \simulationOriginalCaption{#1}{#2}%
  \else
    \@IEEEfigurecaptionsepspace
    \begingroup
      \normalfont\sffamily\footnotesize\color{black}%
      \noindent{\color{subsectioncolor}Fig.~\thefigure.}\enspace #2\par
    \endgroup
  \fi}
\makeatother
\usepackage{hyperref}
\hypersetup{pdfborder={0 0 0}}

\newcommand{\vect}[1]{\boldsymbol{#1}}

\newcommand{\A}{A}
\newcommand{\F}{F}
\newcommand{\norm}[1]{\left\lVert #1 \right\rVert}
\newcommand{\abs}[1]{\left\lvert #1 \right\rvert}

\begin{document}

\title{From Image Entropy Minimization to Projection Fidelity: Coarse-to-Fine Geometric Self-Calibration for CBCT}

\author{\centerline{Tong Lin, Xi Wang, Tao Wang, Tianling Lyu, Xu Ji, Yikun Zhang, and Yang Chen%
\thanks{This work was supported in part by the International (Regional) Cooperation and Exchange Program of the National Natural Science Foundation of China under Grant 62561160154, in part by the National Natural Science Foundation of China under Grants T2225025 and 62401134. The work of Yikun Zhang was supported by Zhishan Young Scholars' Program of Southeast University. This work was also supported by the Big Data Computing Center of Southeast University. }%
\thanks{T. Lin, X. Wang, T. Wang, X. Ji, Y. Zhang, and Y. Chen are with the Laboratory of Image Science and Technology, School of Computer Science and Engineering, Southeast University, Nanjing 210096, China. }
\thanks{Tianling Lyu is with the Academy for Advanced Interdisciplinary Science and Technology, Zhejiang University of Technology, Hangzhou, China. }
}}

\maketitle

\begin{abstract}
Geometric miscalibration degrades cone-beam computed tomography (CBCT), particularly in mechanically unstable systems whose source–detector geometry varies across scans. To address this issue, we propose a phantom-free, coarse-to-fine CBCT geometric self-calibration framework. Stage~1 performs differentiable entropy minimization using an image-intensity metric, obtaining a coarse geometry estimate and a reconstruction with clear structural features for Stage~2. Stage~2 alternates OS-SART reconstruction with geometry refinement driven by Signed Normalized Shearlet Fidelity (SNSF), using inexact bilevel optimization inspired by value-function-free penalty-based gradient descent (PBGD-Free). Both stages use our geometry-differentiable forward- and backprojection operators to compute the required gradients. Experiments with simulated geometric jitter and scans from multiple real CBCT systems demonstrate the effectiveness of the proposed method. Additional ablations support the two-stage design and verify the predicted local sensitivity trends at three calibration key points.
\end{abstract}

\begin{IEEEkeywords}
Cone-beam computed tomography, geometric calibration, self-calibration, bilevel optimization, differentiable reconstruction, Shearlet transform.
\end{IEEEkeywords}

\section{Introduction}
\label{sec:introduction}
\begin{figure*}[t]
\centering
\includegraphics[width=\textwidth]{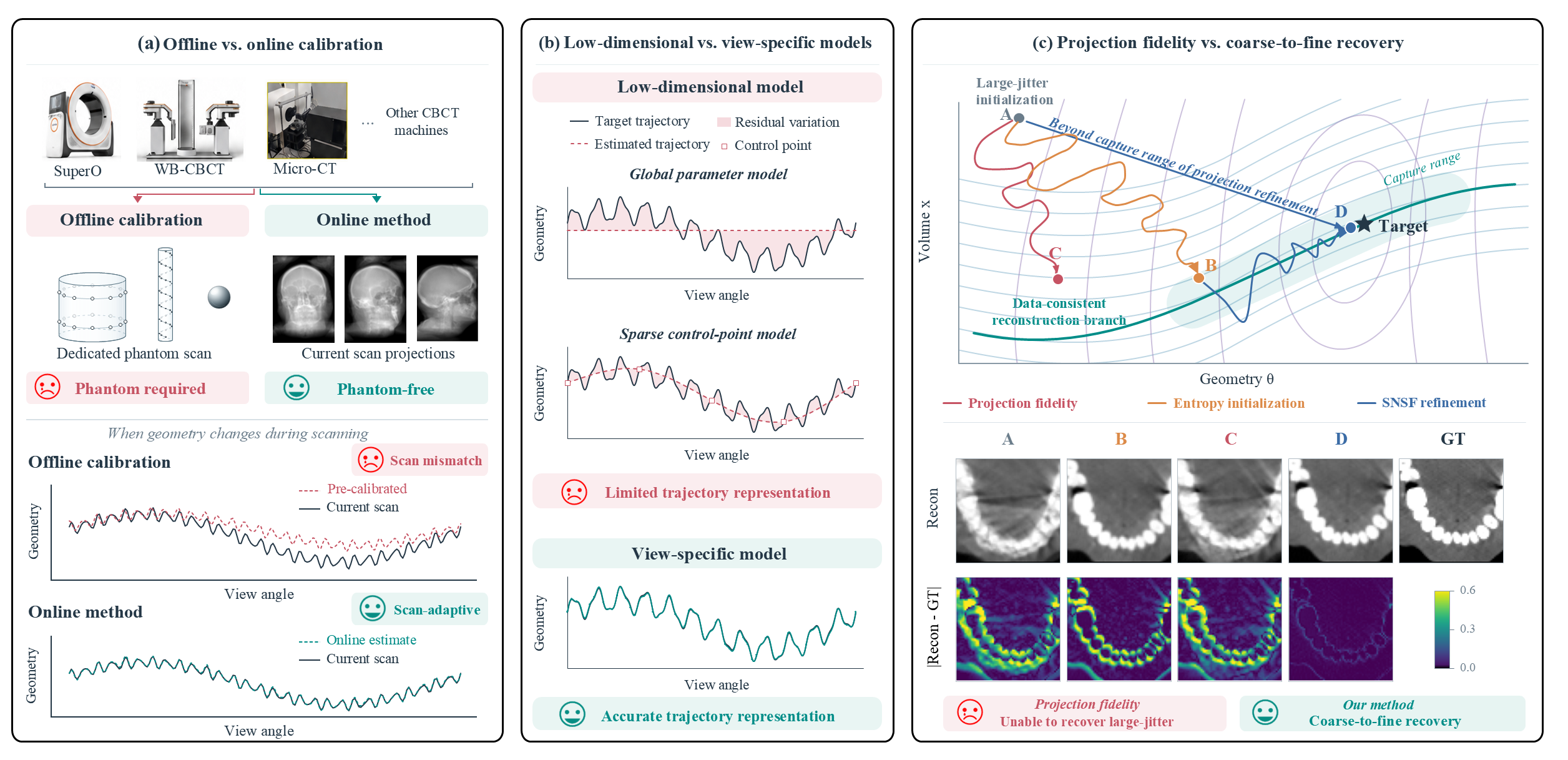}
\caption{(a) Offline calibration requires dedicated phantom scans and system-specific workflows; our phantom-free online method estimates geometry from current scan projections. Pre-calibrated geometry can exhibit scan mismatch, whereas online estimates adapt to the current scan. (b) Low-dimensional models, including global parameter models and sparse control-point models, have limited trajectory representation for rapid view-specific variation; the view-specific model provides accurate trajectory representation in the schematic. (c) The schematic contrasts the limited capture range of direct projection fidelity from a large-jitter initialization with differentiable entropy minimization followed by SNSF refinement toward the target. The lower panels show reconstructions and difference maps for the 5-mm root-mean-square (RMS) jitter case per component: A, initialization; B, Stage~1 endpoint; C, direct SNSF refinement without Stage~1; D, the coarse-to-fine result; and GT, ground truth.}
\label{fig:method-landscape}
\end{figure*}

\IEEEPARstart{C}{one-beam} computed tomography (CBCT) reconstructs a three-dimensional attenuation volume from projections acquired along a source--detector trajectory. Accurate geometry is essential: detector shifts and angular deviations caused by gantry flex, vibration, focal-spot drift, or changes in pose and payload can introduce blur and reconstruction artifacts. Conventional calibration estimates geometry from dedicated fiducials, typically ball bearings in a known configuration~\cite{cho2005,daly2008}. As contrasted in Fig.~\ref{fig:method-landscape}(a), it requires a dedicated phantom scan and system-specific processing, whereas our phantom-free online method estimates scan-specific geometry from the current scan projections. System-specific workflows also complicate transfer across scanner configurations~\cite{daly2008,luo2019multilens,lin2025upright}. More fundamentally, a pre-calibrated trajectory is reliable only while the system can reproduce it. Gravity-induced flex in mobile C-arms~\cite{daly2008}, complex robotic trajectories~\cite{ouadah2016}, and focal-spot or thermal drift in micro- and nano-CT~\cite{salmon2009,liu2023} can cause scan mismatch between the pre-calibrated trajectory and the current scan geometry. Registration-based calibration offers an alternative but requires a reference image~\cite{mitchell2015}, which may be unavailable.

Self-calibration estimates geometry from the object projections themselves. Reconstruction-domain autofocus methods optimize an image-quality measure over a low-dimensional geometry model. Kingston \emph{et al.} maximized sharpness over scan-invariant misalignment parameters~\cite{kingston2011}, while Meng \emph{et al.} used detector sum-of-projections (SOP) symmetry and simplex simulated annealing to estimate five global parameters~\cite{meng2013}. These shared parameters describe installation errors but cannot represent general view-dependent jitter, as illustrated in Fig.~\ref{fig:method-landscape}(b). Kyriakou \emph{et al.} allowed angular variation by minimizing entropy with simplex search over geometric control points~\cite{kyriakou2008}. Sparse control points capture smooth trajectory changes but may miss rapid view-specific variation. Adding degrees of freedom increases derivative-free search cost. This tradeoff motivates a view-specific model with independent geometry updates for each view.

Projection-consistency methods avoid repeated three-dimensional reconstruction. Epipolar consistency conditions (ECC) compare signed derivatives of two-dimensional Radon transforms with respect to line offset, evaluated at corresponding epipolar lines to exploit redundancy between cone-beam views~\cite{aichert2015}. ECC provides a reconstruction-free calibration signal, but assumes that the object is fully visible in the compared views. Truncation and other non-geometric inconsistencies can corrupt the metric. Its geometric sensitivity also depends on the trajectory and selected view pairs, leaving some parameter directions poorly constrained.

Differentiable tomography propagates image- or projection-domain objectives directly to acquisition parameters. Gradient-based geometry learning has been demonstrated for fan-beam CT~\cite{thies2023} and CBCT~\cite{thies2024gradient}. Haouchat \emph{et al.} use B-spline ray-tracing gradients for joint volume reconstruction and view-specific geometry calibration, including source displacements, angular errors, and detector offsets, by minimizing quadratic projection fidelity~\cite{haouchat2026}.

However, their joint calibration remains a nonconvex quadratic projection-fitting problem: smooth geometry gradients alone do not ensure correct recovery when volume changes can compensate geometric errors. A small pixelwise projection mean squared error (MSE) can therefore coexist with inaccurate geometry, and direct refinement can remain sensitive to initialization. Here, capture range denotes the range of initial geometry errors from which projection fidelity refinement achieves accurate geometry recovery under the selected reconstruction and optimization schedule. We address these practical limitations with entropy-based coarse initialization followed by Signed Normalized Shearlet Fidelity (SNSF) refinement.

Our coarse-to-fine framework (Fig.~\ref{fig:differential-projector}) first minimizes reconstruction entropy through Feldkamp--Davis--Kress (FDK) reconstruction, then alternates warm-started OS-SART with SNSF-driven geometry updates through differentiable forward projection. SNSF emphasizes signed, RMS-normalized directional high-frequency residuals with a robust penalty. In Fig.~\ref{fig:method-landscape}(c), at 5-mm RMS jitter per component, entropy initialization moves A to B and subsequent SNSF refinement reaches D, whereas direct SNSF refinement ends at C. After the same entropy initialization, replacing pixelwise MSE with SNSF also reduces geometry error in our objective ablation.

The contributions of this paper are as follows.
\begin{itemize}
\item We propose differentiable entropy minimization for coarse-to-fine geometry recovery at big jitter levels where direct projection-domain fidelity refinement fails.
\item We propose SNSF for geometry refinement, demonstrating improved recovery over pixelwise projection MSE under the tested conditions, and derive local flatness and geometry-gradient stability bounds near a data-consistent reconstruction.
\item We integrate both objectives into a projection-only, phantom-free framework that supports view-specific geometry, combining warm-started OS-SART reconstruction with SNSF refinement through inexact bilevel optimization inspired by value-function-free penalty-based gradient descent (PBGD-Free)~\cite{jiang2025}.
\end{itemize}

\section{Method}
\label{sec:method}
\subsection{Differentiable Framework Based on Geometry-Parameterized Projection}
\label{sec:operators}

\begin{figure*}[t]
\centering
\includegraphics[width=\textwidth]{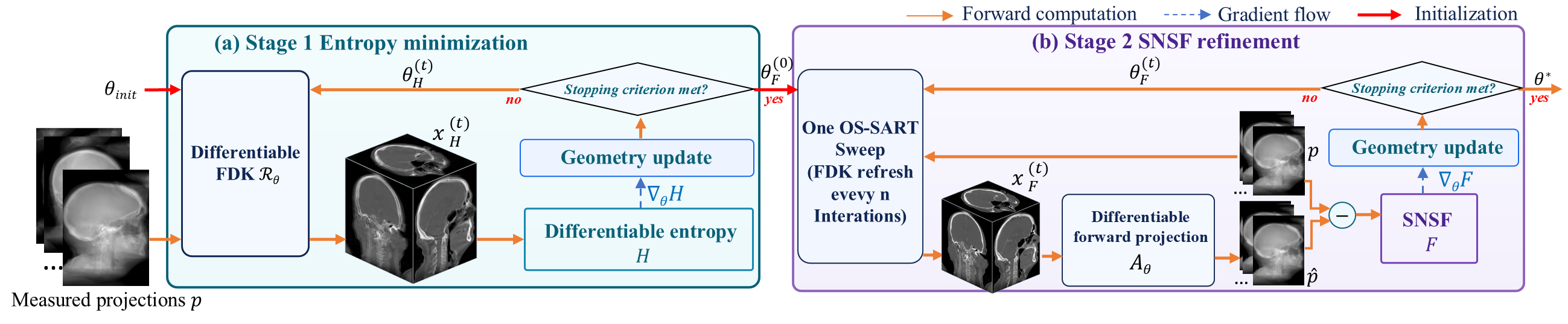}
\caption{Coarse-to-fine geometric self-calibration. (a) Stage~1 performs entropy minimization and updates $\vect{\theta}_H^{(t)}$ by differentiating reconstruction entropy through FDK. (b) Stage~2 performs SNSF refinement: it obtains $\vect{x}_F^{(t)}$ from one nonnegative warm-started ordered-subsets simultaneous algebraic reconstruction technique (OS-SART) sweep under $\vect{\theta}_F^{(t)}$, then updates geometry using SNSF through differentiable forward projection. FDK refreshes the reconstruction input every $n$ iterations ($n=20$). Stopping uses prescribed stage iteration counts. Orange, dashed blue, and red arrows denote forward computation, gradient flow, and initialization, respectively.}
\label{fig:differential-projector}
\end{figure*}

Let $\vect{p}=(\vect{p}_1,\ldots,\vect{p}_N)$ denote the stacked preprocessed projections, $\vect{x}$ the attenuation volume, and $\vect{\theta}=(\vect{\theta}_1,\ldots,\vect{\theta}_N)$ the view-specific geometry. Measurements are modeled as $\vect{p}_i=\A_{\vect{\theta}_i}(\vect{x})+\vect{n}_i$, where $\vect{n}_i$ includes noise and residual model mismatch. As illustrated in Fig.~\ref{fig:differential-projector}, the two-stage method is implemented in a differentiable computational framework built on a geometry-parameterized ray-driven forward projector $\A_{\vect{\theta}}$ and an FDK-weighted backprojector $\mathcal{R}^{\mathrm{BP}}_{\vect{\theta}}$. They share the view-specific geometry vector
\begin{equation}
\vect{\theta}_i=\left(\beta_i,\mathrm{SOD}_i,\mathrm{SDD}_i,
u_{0,i},v_{0,i},s_{x,i},s_{y,i},s_{z,i}\right),
\label{eq:operator-geometry}
\end{equation}
where $\beta_i$ is the view angle, $(u_{0,i},v_{0,i})$ is the detector center, $(s_{x,i},s_{y,i},s_{z,i})$ is the source displacement, and SOD/SDD denote source--object distance and source--detector distance, respectively, with the object reference at the isocenter. A physically meaningful subset is activated for each experiment. The plotted detector U/V and source Z offsets are $\Delta u_i=u_{0,i}-u_{0,i}^{\mathrm{nom}}$, $\Delta v_i=v_{0,i}-v_{0,i}^{\mathrm{nom}}$, and $\Delta s_{z,i}=s_{z,i}-s_{z,i}^{\mathrm{nom}}$. The $\mathrm{nom}$ denotes the nominal coordinate convention. Following Fig.~\ref{fig:differential-projector}, $(\vect{\theta}_H^{(t)},\vect{x}_H^{(t)})$ and $(\vect{\theta}_F^{(t)},\vect{x}_F^{(t)})$ denote Stage~1 and Stage~2 iterates, respectively. Each stage has its own counter $t$. $\vect{\theta}$ and $\vect{x}$ denote generic arguments in operator definitions and local analysis.

For source position $\vect{o}_i$, detector point $\vect{q}_{ij}$, and unit direction $\vect{d}_{ij}=(\vect{q}_{ij}-\vect{o}_i)/\norm{\vect{q}_{ij}-\vect{o}_i}$, the forward model is approximated by
\begin{equation}
\left[\A_{\vect{\theta}_i}(\vect{x})\right]_j
\approx \sum_{k\in\mathcal{K}_{ij}}
\widetilde{x}\!\left(\vect{o}_i+t_{ijk}\vect{d}_{ij}\right)\Delta\ell,
\label{eq:differentiable-forward}
\end{equation}
where $\widetilde{x}$ is the trilinear extension of the volume and $\mathcal{K}_{ij}$ contains samples on the in-volume ray segment. The corresponding weighted backprojection is
\begin{equation}
\left[\mathcal{R}^{\mathrm{BP}}_{\vect{\theta}}(\vect{p})\right]_{\vect{v}}
=\sum_i w_i(\vect{v};\vect{\theta}_i)\,
\widetilde{p}_i\!\left(\vect{\pi}_{\vect{\theta}_i}(\vect{v})\right),
\label{eq:differentiable-backprojection}
\end{equation}
where $\vect{\pi}_{\vect{\theta}_i}$ maps a voxel center to detector coordinates, $w_i$ is the cone-beam distance weight, and $\widetilde{p}_i$ denotes bilinear detector interpolation. We reserve $\mathcal{R}_{\vect{\theta}}$ for the complete FDK reconstruction map, which combines FDK filtering, the weighted backprojection $\mathcal{R}^{\mathrm{BP}}_{\vect{\theta}}$, normalization, and nonnegativity truncation. The differentiable operators provide the two geometry-gradient pathways required by the framework:
\begin{equation}
\begin{aligned}
\nabla_{\vect{\theta}}H\!\left(\mathcal{R}_{\vect{\theta}}(\vect{p})\right)
&=J_{\vect{\theta}}[\mathcal{R}_{\vect{\theta}}(\vect{p})]^{\mathsf T}\nabla_{\vect{x}}H,\\
\nabla_{\vect{\theta}}\F(\vect{\theta},\vect{x})
&=J_{\vect{\theta}}[\A_{\vect{\theta}}(\vect{x})]^{\mathsf T}
\nabla_{\widehat{\vect{p}}}\F.
\end{aligned}
\label{eq:framework-gradient-paths}
\end{equation}
Here, $J_{\vect{\theta}}[\cdot]$ denotes a Jacobian with respect to geometry. The operators serve as the computational layer that enables entropy minimization and SNSF refinement. A CUDA implementation of the differentiable forward- and backprojection components is available at \url{https://github.com/TomSHINING/diff-geoCali}.

\subsection{Differentiable Entropy Minimization}
\label{sec:entropy}
Stage~1 performs entropy minimization, starting from $\vect{\theta}_H^{(0)}=\vect{\theta}_{\mathrm{init}}$ and evaluates $\vect{x}_H^{(t)}=\mathcal{R}_{\vect{\theta}_H^{(t)}}(\vect{p})$. It estimates a coarse geometry by minimizing differentiable reconstruction entropy:
\begin{equation}
\underset{\vect{\theta}_H\in\Theta}{\operatorname{min}}\;H\!\left(\mathcal{R}_{\vect{\theta}_H}(\vect{p})\right).
\label{eq:entropy}
\end{equation}
Here, $\Theta$ denotes the active geometry parameterization. The FDK map includes filtering, backprojection, angular normalization, and nonnegativity truncation. At each iteration, entropy is estimated from a random 10\% subset of voxels within a fixed cylindrical ROI to reduce GPU memory usage. The sampled voxel values $v_j$ enter soft bins with edges $\{a_b,b_b\}_{b=1}^{B}$:
\begin{equation}
\begin{aligned}
h_b&=\sum_j\left[\sigma\!\left(s(v_j-a_b)\right)-\sigma\!\left(s(v_j-b_b)\right)\right],\\
q_b&=\frac{h_b}{\sum_{b'}h_{b'}+\epsilon},\qquad
H=-\sum_{b:q_b>\epsilon}q_b\log q_b.
\end{aligned}
\label{eq:softentropy}
\end{equation}
Here, $\sigma(z)=(1+e^{-z})^{-1}$ is the logistic sigmoid. The parameter $s>0$ controls bin steepness, and $\epsilon>0$ is a numerical stabilizer. The implemented $H$ is a piecewise-differentiable soft-histogram entropy approximation. Automatic differentiation treats the current set of retained bins $\{b:q_b>\epsilon\}$ as fixed.

The terminal geometry $\vect{\theta}^{(0)}=\vect{\theta}_H^{(T_1)}$ initializes Stage~2 as $\vect{\theta}_F^{(0)}=\vect{\theta}^{(0)}$. The terminal FDK volume $\vect{x}_H^{(T_1)}=\mathcal{R}_{\vect{\theta}^{(0)}}(\vect{p})$ initializes reconstruction.

Entropy minimization provides a coarse geometry, not evidence of geometric correctness: intensity rescaling, out-of-field support, or histogram truncation can lower it without correcting geometry. Its utility is therefore assessed through geometric error and its effect on subsequent refinement.

\subsection{Signed Normalized Shearlet Fidelity}
\label{sec:shearlet}
Given a current volume and geometry, let $\widehat{\vect{p}}=\A_{\vect{\theta}}(\vect{x})$ be the predicted projections. Both $\widehat{\vect{p}}$ and $\vect{p}$ undergo the same fixed Gaussian preprocessing and detector-boundary crop, denoted by the linear operator $\mathcal{B}$. For each high-pass Shearlet subband $k$, $\mathcal{S}_k$ denotes the linear directional analysis operator and $r_k>0$ its filter root-mean-square (RMS) response. We define Signed Normalized Shearlet Fidelity (SNSF) as
\begin{equation}
\F(\vect{\theta},\vect{x})=
\sum_{\ell\in\mathcal{L}}\frac{w_\ell}{|\mathcal{K}_\ell|}
\sum_{k\in\mathcal{K}_\ell}
\operatorname{mean}\left[
\rho_{\kappa}\!\left(
\frac{\mathcal{S}_k\mathcal{B}(\widehat{\vect{p}}-\vect{p})}{r_k}
\right)\right],
\label{eq:upper}
\end{equation}
where $\mathcal{L}$ is the retained high-pass scale set, $\mathcal{K}_\ell$ is the set of bands at scale $\ell$, $w_\ell>0$ is a scale weight, and $\rho_{\kappa}(u)=\sqrt{u^2+\kappa^2}$ with $\kappa>0$ is the Charbonnier penalty. The scale index $\ell$ is distinct from the histogram steepness $s$ in Eq.~\eqref{eq:softentropy}.

The residual is transformed before applying the nonlinear penalty. Because the preprocessing and Shearlet operators are linear, $\mathcal{S}_k\mathcal{B}(\widehat{\vect{p}}-\vect{p})$ retains the signed subband discrepancy. This differs from comparing subband magnitudes, which can discard the sign relation between predicted and observed structure. Filter RMS normalization balances the response scale of individual bands. Averaging within each scale prevents a scale with more directional bands from dominating solely through its cardinality.

The lower objective is nonnegative projection least squares:
\begin{equation}
G(\vect{\theta},\vect{z})=\tfrac12\norm{\A_{\vect{\theta}}\vect{z}-\vect{p}}_2^2,\quad \vect{z}\geq0.
\label{eq:lower-model}
\end{equation}
For analysis, let $\mathcal{S}_G(\vect{\theta})=\operatorname{arg\,min}_{\vect{z}\geq0}G(\vect{\theta},\vect{z})$. With fixed Stage~1 FDK anchor $\vect{x}_a=\vect{x}_H^{(T_1)}$, select $\vect{x}_{\mathrm{dc}}^{\star}=\operatorname{arg\,min}_{\vect{z}\in\mathcal{S}_G}\norm{\vect{z}-\vect{x}_a}_2^2$, uniquely when $\mathcal{S}_G$ is nonempty.

Algorithm~\ref{alg:method} alternates a nonnegative warm-started OS-SART sweep $\mathcal{Q}_{\vect{\theta}}$ with SNSF-driven Adam updates of geometry alone. The finite subsetwise reconstruction approximates lower descent, not an exact gradient step or converged solve. SNSF uses $\nabla_{\vect{\theta}}\F(\vect{\theta}_F^{(t)},\vect{x}_F^{(t)})$ with volume fixed and no differentiation through OS-SART. With periodic FDK refreshes, this is inexact bilevel optimization inspired by PBGD-Free.

\begin{algorithm}[H]
\caption{Phantom-free, coarse-to-fine geometric self-calibration}
\label{alg:method}
\small
\begin{algorithmic}[1]
\STATE \textbf{Input:} projections $\vect{p}$, initial geometry $\vect{\theta}_{\mathrm{init}}$; iteration counts $T_1,T_2$; steps $\eta_H,\eta_F$; FDK period $n$
\STATE \textbf{Stage~1: Entropy minimization}
\STATE $\vect{\theta}_H^{(0)}\leftarrow\vect{\theta}_{\mathrm{init}}$
\FOR{$t=0,\ldots,T_1-1$}
\STATE $\vect{x}_H^{(t)}\leftarrow\mathcal{R}_{\vect{\theta}_H^{(t)}}(\vect{p})$
\STATE $\vect{g}_H\leftarrow\left.\nabla_{\vect{\theta}}H(\mathcal{R}_{\vect{\theta}}(\vect{p}))\right|_{\vect{\theta}=\vect{\theta}_H^{(t)}}$
\STATE $\vect{\theta}_H^{(t+1)}\leftarrow\operatorname{Adam}(\vect{\theta}_H^{(t)},\vect{g}_H;\eta_H)$
\ENDFOR
\STATE $\vect{\theta}^{(0)}\leftarrow\vect{\theta}_H^{(T_1)}$,\quad $\vect{x}_a\leftarrow\mathcal{R}_{\vect{\theta}^{(0)}}(\vect{p})$
\STATE \textbf{Stage~2: SNSF refinement}
\STATE $\vect{\theta}_F^{(0)}\leftarrow\vect{\theta}^{(0)}$,\quad $\vect{x}_F^{(-1)}\leftarrow\vect{x}_a$
\STATE Initialize the Stage~2 geometry optimizer
\FOR{$t=0,\ldots,T_2-1$}
\STATE $\vect{x}_{\mathrm{in}}^{(t)}\leftarrow\vect{x}_F^{(t-1)}$
\IF{$t>0$ and $t\bmod n=0$}
\STATE $\vect{x}_{\mathrm{in}}^{(t)}\leftarrow\mathcal{R}_{\vect{\theta}_F^{(t)}}(\vect{p})$ \COMMENT{FDK refresh}
\ENDIF
\STATE $\vect{x}_F^{(t)}\leftarrow\mathcal{Q}_{\vect{\theta}_F^{(t)}}(\vect{x}_{\mathrm{in}}^{(t)};\vect{p})$ \COMMENT{nonnegative}
\STATE $\widehat{\vect{p}}\leftarrow\A_{\vect{\theta}_F^{(t)}}(\vect{x}_F^{(t)})$
\STATE Evaluate $\F(\vect{\theta}_F^{(t)},\vect{x}_F^{(t)})$ from signed Shearlet subbands of $\mathcal{B}(\widehat{\vect{p}}-\vect{p})$ using Eq.~\eqref{eq:upper}
\STATE $\vect{g}_F\leftarrow\nabla_{\vect{\theta}}\F(\vect{\theta}_F^{(t)},\vect{x}_F^{(t)})$
\STATE $\vect{\theta}_F^{(t+1)}\leftarrow\operatorname{Adam}(\vect{\theta}_F^{(t)},\vect{g}_F;\eta_F)$
\ENDFOR
\STATE \textbf{Output:} calibrated geometry $\vect{\theta}^{\ast}\leftarrow\vect{\theta}_F^{(T_2)}$
\end{algorithmic}
\end{algorithm}

Here, $\vect{x}_{\mathrm{in}}^{(t)}$ denotes the OS-SART input, while $\vect{x}_F^{(t)}$ is its output at geometry $\vect{\theta}_F^{(t)}$, as in Fig.~\ref{fig:differential-projector}. The initial buffer $\vect{x}_F^{(-1)}=\vect{x}_a$ precedes the first sweep. FDK refreshes at $t=n,2n,\ldots$ ($n=20$) retain geometry and Adam state.

\raggedbottom
\subsection{Geometry--Volume Compensation, Local Flatness, and Stability of Inexact Geometry Gradients}
\label{sec:flatness}
\label{sec:algorithm}
Using the measurement relation $\vect{p}=\A_{\vect{\theta}}(\vect{x})+\vect{n}$, define the feasible data-consistent set
\begin{equation}
\mathcal{C}_{\xi}(\vect{\theta})=
\{\vect{x}\geq0:\norm{\A_{\vect{\theta}}\vect{x}-\vect{p}}_W\leq\xi\}.
\label{eq:consistent-set}
\end{equation}
Here, $\xi\geq0$ is a projection-residual tolerance, $W$ is a symmetric positive-definite weighting matrix, and $\norm{\vect{z}}_W=(\vect{z}^{\mathsf T}W\vect{z})^{1/2}$. Unweighted pixelwise projection MSE corresponds to $W=I$.
At a fixed differentiable ray-intersection branch, linearization about $(\bar{\vect{\theta}},\bar{\vect{x}})$ gives
\begin{equation}
\A_{\bar{\vect{\theta}}+\delta\vect{\theta}}(\bar{\vect{x}}+\delta\vect{x})-\vect{p}
\simeq\bar{\vect{r}}+\A_{\bar{\vect{\theta}}}\delta\vect{x}+J_{\bar{\vect{\theta}}}^{\A}\delta\vect{\theta},
\label{eq:local-coupling}
\end{equation}
where $\bar{\vect{r}}=\A_{\bar{\vect{\theta}}}\bar{\vect{x}}-\vect{p}$ and $J_{\bar{\vect{\theta}}}^{\A}=\partial_{\vect{\theta}}(\A_{\vect{\theta}}\bar{\vect{x}})|_{\bar{\vect{\theta}}}$ is the forward-model geometry Jacobian. Thus,
\begin{equation}
\A_{\bar{\vect{\theta}}}\delta\vect{x}\simeq-J_{\bar{\vect{\theta}}}^{\A}\delta\vect{\theta}
\label{eq:compensation}
\end{equation}
describes geometry errors locally absorbed by volume changes, as illustrated in the upper part of Fig.~\ref{fig:method-landscape}(c). 

\begin{theorem}[Local residual compensation]
\label{thm:compensation}
For $\vect{r}=\A_{\vect{\theta}}\vect{x}-\vect{p}$, write
Eq.~\eqref{eq:upper} in the separable form
\begin{equation*}
\F=\sum_j a_j\rho_{\kappa}([D\vect{r}]_j).
\end{equation*}
Here, $D$ stacks the signed
operators $\mathcal{S}_k\mathcal{B}/r_k$, and $a_j>0$ includes the
corresponding scale, directional, and spatial-averaging weights.  At
$(\bar{\vect{\theta}},\bar{\vect{x}})$, let
\begin{equation}
\bar T=
\operatorname{diag}\!\left(
\sqrt{a_j\rho_{\kappa}''([D\bar{\vect{r}}]_j)}
\right)D,
\qquad
\rho_{\kappa}''(u)=\frac{\kappa^2}{(u^2+\kappa^2)^{3/2}}.
\label{eq:shearlet-local-metric}
\end{equation}
Then the Hessian of $\F$ with respect to the projection residual, evaluated at the linearization point, is
$\left.\nabla_{\vect{r}}^2\F\right|_{\vect{r}=\bar{\vect{r}}}=\bar T^{\mathsf T}\bar T$. Under the
first-order residual model in Eq.~\eqref{eq:local-coupling}, the part of
the associated local quadratic form that cannot be removed by an
unconstrained infinitesimal volume perturbation is
\begin{equation}
\begin{aligned}
&\min_{\delta\vect{x}}
\norm{\bar T\bigl(
\A_{\bar{\vect{\theta}}}\delta\vect{x}
+J_{\bar{\vect{\theta}}}^{\A}\delta\vect{\theta}
\bigr)}^2 \\
&\quad=
\norm{\left[
I-(\bar T\A_{\bar{\vect{\theta}}})
(\bar T\A_{\bar{\vect{\theta}}})^{\dagger}
\right]\bar T J_{\bar{\vect{\theta}}}^{\A}\delta\vect{\theta}}^2.
\end{aligned}
\label{eq:uncompensated-geometry}
\end{equation}
In particular, this quantity vanishes if and only if
$\bar T J_{\bar{\vect{\theta}}}^{\A}\delta\vect{\theta}$ belongs to
$\operatorname{range}(\bar T\A_{\bar{\vect{\theta}}})$.
\end{theorem}
\noindent\textit{Proof.} Since $D$ is linear, differentiating the
separable loss with respect to $\vect{r}$ gives
\begin{equation*}
\begin{aligned}
\left.\nabla_{\vect{r}}^2\F\right|_{\vect{r}=\bar{\vect{r}}}
&=D^{\mathsf T}\operatorname{diag}\!\left(
a_j\rho_{\kappa}''([D\bar{\vect{r}}]_j)\right)D\\
&=\bar T^{\mathsf T}\bar T.
\end{aligned}
\end{equation*}
The remaining minimization is an unconstrained linear least-squares
problem.  Its minimum-norm residual is the orthogonal projection of
$\bar T J_{\bar{\vect{\theta}}}^{\A}\delta\vect{\theta}$ onto the complement of
$\operatorname{range}(\bar T\A_{\bar{\vect{\theta}}})$, which yields
Eq.~\eqref{eq:uncompensated-geometry} and the stated zero-residual
condition. \hfill$\square$

Weighted pixelwise projection MSE gives the analogous metric with
$\bar T=W^{1/2}$ (up to the loss convention).
Equation~\eqref{eq:uncompensated-geometry} characterizes geometry-induced
residual curvature remaining after unconstrained volume compensation.
Relative to MSE, selected high-pass bands can attenuate low-frequency
mismatch, RMS normalization reduces subband scale imbalance, and
$\abs{\rho_\kappa'(u)}\leq1$ limits the influence of large residual coefficients.
These mechanisms can benefit geometry updates when the retained bands
preserve sufficient geometry sensitivity; they do not eliminate exact
compensation or establish improved structural identifiability.

For fixed geometry and anchor, choose $\xi$ no smaller than the selected lower minimizer's residual, giving $\vect{x}_{\mathrm{dc}}^{\star}\in\mathcal{C}_{\xi}$. OS-SART proximity remains an assumption. Assume $\nabla_{\vect{x}}\F$ is $L$-Lipschitz near this reference and

\begin{equation}
\norm{\nabla_{\vect{x}}\F(\vect{\theta},\vect{x}_{\mathrm{dc}}^{\star})}
\leq \varepsilon_F.
\label{eq:gradient-bound}
\end{equation}
These conditions hold locally when the projector and normalized Shearlet operators are bounded, since
$0\leq\rho_{\kappa}''(u)\leq1/\kappa$.
Moreover, a small normalized residual implies a small
$\varepsilon_F$.

\begin{theorem}[Conditional local flatness]
\label{thm:flatness} Fix $\vect{\theta}$, a data-consistent reconstruction $\vect{x}_{\mathrm{dc}}^{\star}$, and $R>0$. For feasible $\vect{x}_{\mathrm{dc}}^{\star}+\vect{e}$ with $\norm{\vect{e}}\leq R$,
\begin{equation}
\abs{\F(\vect{\theta},\vect{x}_{\mathrm{dc}}^{\star}+\vect{e})-\F(\vect{\theta},\vect{x}_{\mathrm{dc}}^{\star})}
\leq\varepsilon_F\norm{\vect{e}}+\frac{L}{2}\norm{\vect{e}}^2.
\label{eq:tight-local-bound}
\end{equation}
For $\tau>0$ and $1<\alpha\leq1.5$, this implies the relaxed flatness bound
\begin{equation}
\begin{gathered}
\abs{\F(\vect{\theta},\vect{x}_{\mathrm{dc}}^{\star}+\vect{e})-\F(\vect{\theta},\vect{x}_{\mathrm{dc}}^{\star})}
\leq c_\alpha\norm{\vect{e}}^\alpha+\delta_\tau,\\[3pt]
c_\alpha=\tfrac{L+\tau}{2}R^{2-\alpha},\qquad
\delta_\tau=\tfrac{\varepsilon_F^2}{2\tau}.
\end{gathered}
\label{eq:local-flatness}
\end{equation}
\end{theorem}
\medskip
\noindent\textit{Proof.} Taylor's integral remainder and
Eq.~\eqref{eq:gradient-bound} give Eq.~\eqref{eq:tight-local-bound}.
The estimates
\begin{equation*}
\begin{aligned}
\varepsilon_F\norm{\vect{e}}
&\leq \frac{\tau}{2}\norm{\vect{e}}^2
+\frac{\varepsilon_F^2}{2\tau},\\[2pt]
\norm{\vect{e}}^2
&\leq R^{2-\alpha}\norm{\vect{e}}^\alpha
\end{aligned}
\end{equation*}
then yield Eq.~\eqref{eq:local-flatness}. \hfill$\square$

When $D\vect{r}=0$ at the selected data-consistent reconstruction, the linear term vanishes and volume sensitivity is quadratic. For nonzero residuals, the additive slack accounts for residual-dependent first-order effects. This local flatness form motivates the PBGD-Free-inspired design~\cite{jiang2025}.

The local reconstruction neighborhood used in the analysis is
\begin{equation}
\mathcal{N}_R=\{(\vect{\theta},\vect{x}):\norm{\vect{x}-\vect{x}_{\mathrm{dc}}^{\star}(\vect{\theta})}\leq R\}.
\label{eq:reconstruction-neighborhood}
\end{equation}
\begin{theorem}[Stability of inexact geometry gradients]
\label{thm:gradient-stability}
At $\vect{\theta}=\vect{\theta}_F^{(t)}$, let $\vect{x}_F^{(t)}=\vect{x}_{\mathrm{dc}}^{\star}(\vect{\theta})+\vect{e}_t$ lie in $\mathcal{N}_R$. Suppose $\nabla_{\vect{\theta}}\F$ is $L_{\theta x}$-Lipschitz in volume throughout this neighborhood. Then
\begin{equation}
\norm{\nabla_{\vect{\theta}}\F(\vect{\theta},\vect{x}_F^{(t)})-\nabla_{\vect{\theta}}\F(\vect{\theta},\vect{x}_{\mathrm{dc}}^{\star})}
\leq L_{\theta x}\norm{\vect{e}_t}.
\label{eq:geometry-gradient-stability}
\end{equation}
If the selected data-consistent reconstruction branch is differentiable with $\norm{J_{\vect{\theta}}[\vect{x}_{\mathrm{dc}}^{\star}]}\leq C_x$, define $f(\vect{\theta})=\F(\vect{\theta},\vect{x}_{\mathrm{dc}}^{\star}(\vect{\theta}))$. Under Eq.~\eqref{eq:gradient-bound},
\begin{equation}
\norm{\nabla_{\vect{\theta}}\F(\vect{\theta},\vect{x}_F^{(t)})-\nabla f(\vect{\theta})}
\leq L_{\theta x}\norm{\vect{e}_t}+C_x\varepsilon_F.
\label{eq:bilevel-gradient-error}
\end{equation}
\end{theorem}
\noindent\textit{Proof.} Equation~\eqref{eq:geometry-gradient-stability} follows from the Lipschitz assumption. The chain rule gives $\nabla f=\nabla_{\vect{\theta}}\F+(J_{\vect{\theta}}[\vect{x}_{\mathrm{dc}}^{\star}])^{\mathsf T}\nabla_{\vect{x}}\F$, with both partial gradients evaluated at $(\vect{\theta},\vect{x}_{\mathrm{dc}}^{\star})$. Applying the triangle inequality and Eq.~\eqref{eq:gradient-bound} proves Eq.~\eqref{eq:bilevel-gradient-error}. \hfill$\square$

Theorems~\ref{thm:flatness} and~\ref{thm:gradient-stability} motivate the local-sensitivity ablation in Section~\ref{sec:sensitivity-results}. Controlled volume perturbations at the ground-truth geometry and the Stage~1 and Stage~2 endpoints verify the predicted trends in local objective flatness and partial geometry-gradient stability under the tested conditions.

\flushbottom
\section{Experimental Setting}
\label{sec:experiments}
\subsection{Data and Experimental Protocols}
\textit{Simulation study:}
Projections of a three-dimensional head volume are obtained using a simulated CBCT system along a complete circular orbit. The acquisition uses 360 views and SOD/SDD of 600/1000~mm. Calibration considers view-specific detector U/V and source Z offsets, with means of approximately $(3,-3,3)$~mm and standard deviations of approximately 3~mm each. The uncalibrated baseline sets these offsets to zero, and all other geometry parameters are fixed.

\textit{Micro-CT:}
\label{sec:microct-protocol}
Projections of a porous specimen are obtained using a micro-CT system along a complete circular orbit. The acquisition uses 300 views, a $1024^2$ detector spanning $1.381\times1.381$~mm with a pixel pitch of approximately $0.001350$~mm, and SOD/SDD of 211.13/258.05~mm. Calibration uses global detector U/V offsets initialized at $(0,-3.2)$~mm relative to the nominal geometry, with an off-axis reconstruction region centered at world coordinates $(0,0.2,-2.5)$~mm; these settings bring the specimen into the reconstruction field of view. The reference image is reconstructed from the acquired projections using geometry obtained by the simple single-ball phantom calibration developed specifically for multi-lens microscopic CT~\cite{luo2019multilens}.

\textit{SuperO:}
\label{sec:supero-protocol}
Projections of a head are obtained using the SuperO system. The acquisition uses 592 views, a $960^2$ detector spanning $403.2\times403.2$~mm with a pixel pitch of approximately $0.42$~mm. Calibration considers only view-specific detector U/V offsets. The reference image is reconstructed from the acquired projections using a reference trajectory obtained by a separate offline steel-ball calibration~\cite{li2010calibration}.

\textit{WB-CBCT:}
\label{sec:wbcbct-protocol}
Projections of pig leg are obtained using a robotic-arm upright CBCT system. The acquisition uses 300 views, a $1024^2$ detector spanning $426.6\times426.6$~mm with a pixel pitch of approximately $0.417$~mm. Calibration considers view-specific detector U/V and source Z offsets. The reference image is reconstructed from the acquired projections using geometry obtained by the long-Z helical steel-ball phantom and greedy ball-positioning calibration developed specifically for this system~\cite{lin2025upright}.

\textit{Ablation studies:} Two simulation studies isolate the proposed design choices. First, starting from the same Stage~1 endpoint, Stage~2 SNSF is replaced by pixelwise projection MSE, and both variants are run for 1200 iterations. Second, the empirical capture range is examined by running SNSF refinement with and without entropy minimization for independent per-component jitter RMS values of 0.5, 2, and 5~mm.

\textit{Local-sensitivity analysis:} At three fixed geometries (ground truth and the Stage~1/Stage~2 endpoints), we independently construct numerical reference volumes $\vect{x}_{\mathrm{num}}$ from the same measured projections using FDK followed by 60 fixed-geometry OS-SART sweeps. Three matched smooth random directions are added to each reference; the perturbed volumes are clipped to nonnegativity and rescaled to match relative errors $\varepsilon_x=\norm{\widetilde{\vect{x}}-\vect{x}_{\mathrm{num}}}_2/\norm{\vect{x}_{\mathrm{num}}}_2\in\{0.001,0.003,0.01,0.03\}$. We record $\abs{\Delta\F}$ and $\norm{\Delta\nabla_{\vect{\theta}}\F}_2$, where $\Delta\F=\F(\vect{\theta},\widetilde{\vect{x}})-\F(\vect{\theta},\vect{x}_{\mathrm{num}})$ and $\Delta\nabla_{\vect{\theta}}\F=\nabla_{\vect{\theta}}\F(\vect{\theta},\widetilde{\vect{x}})-\nabla_{\vect{\theta}}\F(\vect{\theta},\vect{x}_{\mathrm{num}})$. The latter is the partial gradient with respect to detector U/V and source Z at fixed volume. These measurements assess the local responses predicted by Theorems~\ref{thm:flatness} and~\ref{thm:gradient-stability}.

\subsection{Evaluation}
Reference geometries $\vect{\theta}_{\mathrm{ref}}$ and volumes $\vect{x}_{\mathrm{ref}}$ are used only for evaluation. In simulation, the reference is ground truth. For real scans, it is obtained by offline calibration. Component-wise geometry root-mean-square error (RMSE) is measured across views in the reference coordinate convention. For an evaluated displacement component $c\in\mathcal{J}$, where $\mathcal{J}$ contains the evaluated subset of $\{\Delta u,\Delta v,\Delta s_z\}$, define
\begin{equation*}
\begin{aligned}
\mathrm{RMSE}_{c}&=\left[\frac{1}{N}\sum_{i=1}^{N}(\widehat{c}_i-c_{i,\mathrm{ref}})^2\right]^{1/2},\\
\mathrm{RMSE}_{\mathrm{joint}}&=\left[\frac{1}{|\mathcal{J}|}\sum_{c\in\mathcal{J}}\mathrm{RMSE}_{c}^{2}\right]^{1/2}.
\end{aligned}
\end{equation*}
Here, $\widehat{c}_i$ is the estimated offset and $c_{i,\mathrm{ref}}$ is its reference value; both RMSE measures are in millimeters. Real-data metrics quantify reference agreement rather than absolute accuracy. Structural similarity index measure (SSIM) and peak signal-to-noise ratio (PSNR) use complete floating-point volumes for Micro-CT and SuperO, without anatomical masking or per-method normalization, with the reference maximum-minus-minimum intensity as the data range.

Micro-CT displays slice with image/difference windows of $[-1,2]$/$[-1,1]$. Corresponding windows are $[-160,240]$/$[-200,200]$ Hounsfield units (HU) for SuperO and $[-600,600]$/$[-150,150]$~HU for WB-CBCT.

\subsection{Baselines}
Comparisons include uncalibrated reconstruction, entropy--Nelder--Mead (Kyriakou), sharpness autofocus (Kingston), projection-symmetry calibration (SOP), differentiable joint calibration (DIFF-XRT), epipolar consistency (ECC), entropy minimization (Stage~1), and SNSF refinement (Stage~2). Simulation and Micro-CT include all remaining methods; SuperO and WB-CBCT omit SOP.

\section{Results}
\label{sec:results}
\subsection{Simulation Evaluation}
\label{sec:simulation-results}
Table~\ref{tab:mainresults} shows that Stage~2 achieves the highest SSIM/PSNR (0.9999/65.67~dB) and lowest U/V/source Z RMSE (0.021/0.098/0.136~mm). Compared with DIFF-XRT, PSNR increases by 28.92~dB and all three geometric errors decrease by more than 94\%. DIFF-XRT attains an SSIM of 0.9624 but retains V and source Z errors above 2~mm. 

Stage~1 improves the uncalibrated PSNR from 27.04 to 31.84~dB and reduces U/V errors, but retains a 3.857~mm source Z error. This imbalance supports its role in coarse initialization in Fig.~\ref{fig:differential-projector}(a). Subsequent SNSF refinement reduces all three errors below 0.14~mm, providing the complementary correction in Fig.~\ref{fig:differential-projector}(b).

\begin{table}[t]
\caption{Quantitative comparison on the simulated head case. Best and second-best values are bold and underlined.}
\label{tab:mainresults}
\centering
\scriptsize
\renewcommand{\arraystretch}{1.12}
\setlength{\tabcolsep}{3pt}
\begin{tabular*}{\columnwidth}{@{\extracolsep{\fill}}lccccc@{}}
\toprule
& \multicolumn{2}{c}{Image fidelity}
& \multicolumn{3}{c}{RMSE (mm) $\downarrow$} \\
\cmidrule(lr){2-3}\cmidrule(l){4-6}
Method & SSIM $\uparrow$ & PSNR (dB) $\uparrow$
& $\Delta u$ & $\Delta v$ & $\Delta s_z$ \\
\midrule
Uncalibrated
& 0.7572 & 27.04 & 4.243 & 4.243 & 4.243 \\
Kyriakou \cite{kyriakou2008}
& 0.8060 & 27.87 & 2.543 & 2.843 & 5.133 \\
Kingston \cite{kingston2011}
& 0.7160 & 23.70 & 3.311 & 4.322 & 4.608 \\
SOP \cite{meng2013}
& 0.6401 & 22.22 & 3.114 & 12.194 & 4.243 \\
DIFF-XRT \cite{haouchat2026}
& \underline{0.9624} & \underline{36.75}
& 0.592 & \underline{2.145} & 2.608 \\
ECC \cite{aichert2015}
& 0.9061 & 31.29
& \underline{0.552} & 2.205 & \underline{2.012} \\

\midrule
Stage~1
& 0.9119 & 31.84 & 1.419 & 2.347 & 3.857 \\
\textbf{Stage~2 (ours)}
& \textbf{0.9999} & \textbf{65.67}
& \textbf{0.021} & \textbf{0.098} & \textbf{0.136} \\
\bottomrule
\end{tabular*}
\end{table}

\begin{figure}[!t]
\centering
\includegraphics[width=\columnwidth]{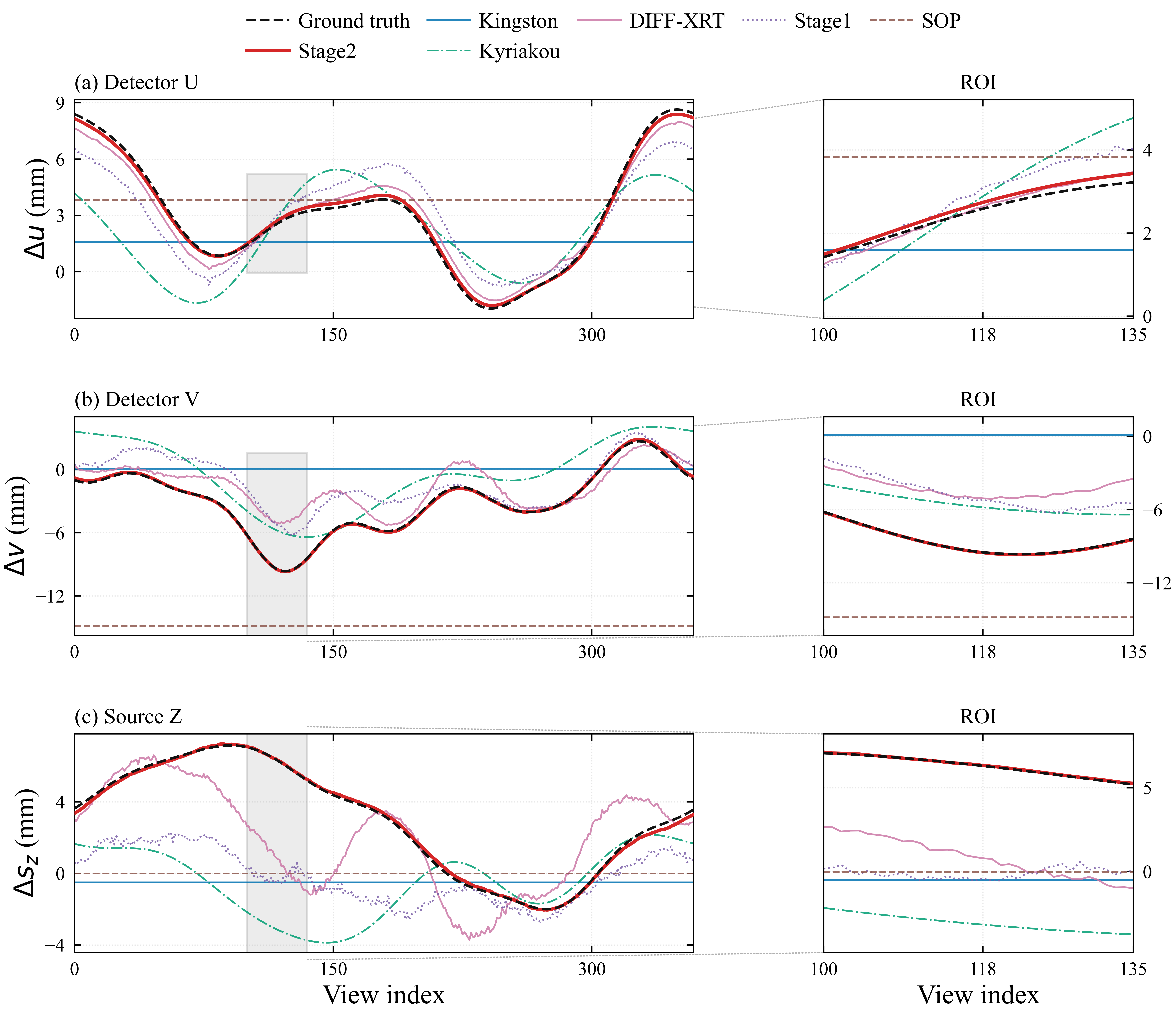}
\caption{Simulated detector U/V and source Z trajectories. Right panels enlarge views 100--135.}
\label{fig:simulation-geometry}
\end{figure}

\begin{figure*}[t]
\centering
\includegraphics[width=\textwidth]{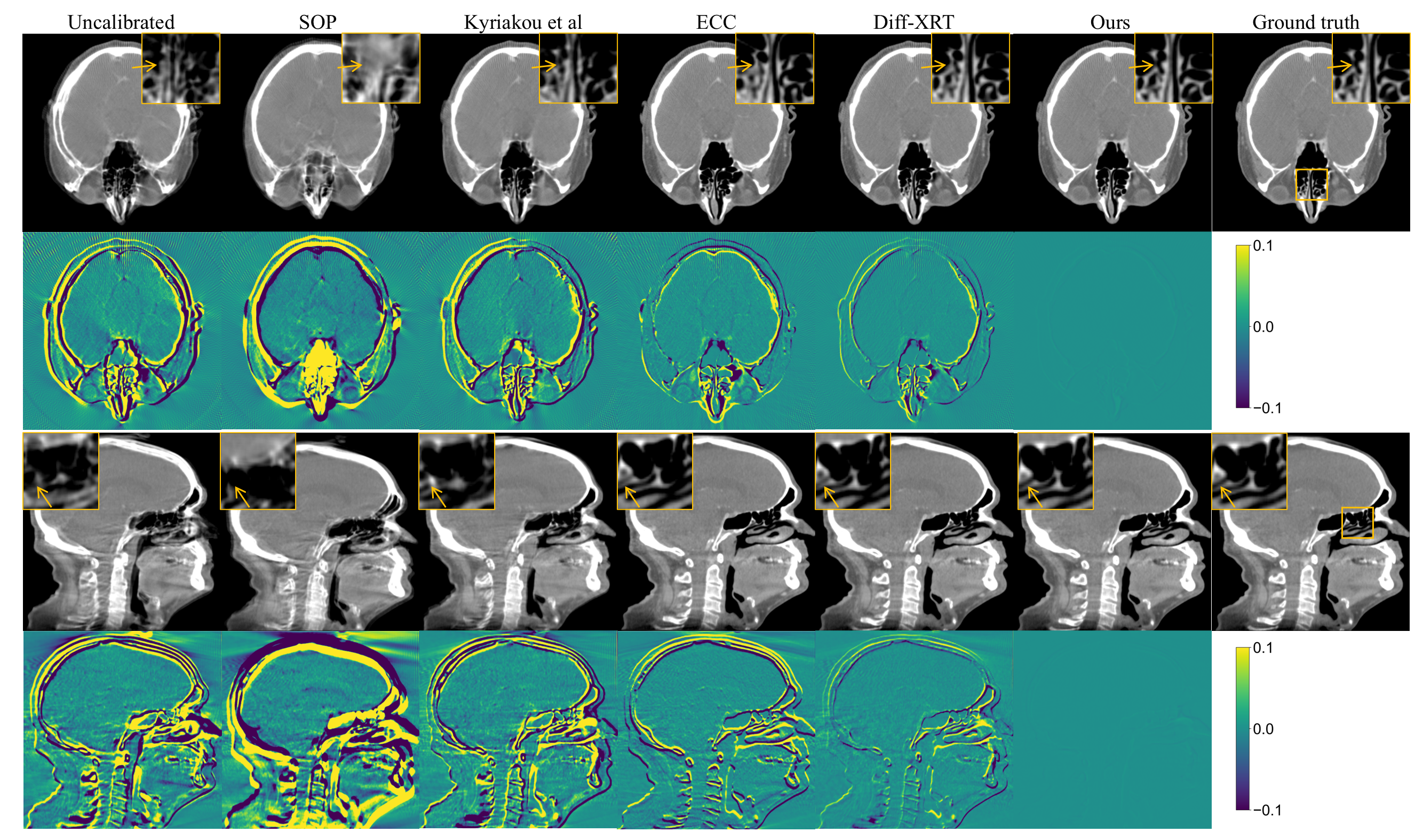}
\caption{Simulated head reconstructions and signed difference maps from ground truth ($[-0.1,0.1]$).}
\label{fig:simulation-reconstructions}
\end{figure*}

Figs.~\ref{fig:simulation-geometry} and~\ref{fig:simulation-reconstructions} illustrate the trajectory flexibility motivated in Fig.~\ref{fig:method-landscape}(b). Constant-offset methods cannot represent the imposed view-dependent jitter; ECC and DIFF-XRT retain local deviations despite following the dominant trend. These deviations accompany structured residuals around fine bony interfaces. With view-specific SNSF refinement, the Stage~2 trajectories nearly overlap ground truth and the edge residuals are strongly suppressed.
\subsection{Real-System Evaluation}
\label{sec:real-results}
Table~\ref{tab:real-results} tests the common calibration strategy motivated in Fig.~\ref{fig:method-landscape}(a) on three real systems. Their references require distinct offline procedures: single-ball multi-lens calibration for Micro-CT~\cite{luo2019multilens}, steel-ball calibration for SuperO~\cite{li2010calibration}, and long-Z helical steel-ball calibration for robotic-arm WB-CBCT~\cite{lin2025upright}.

\begin{figure}[!t]
\centering
\includegraphics[width=\columnwidth]{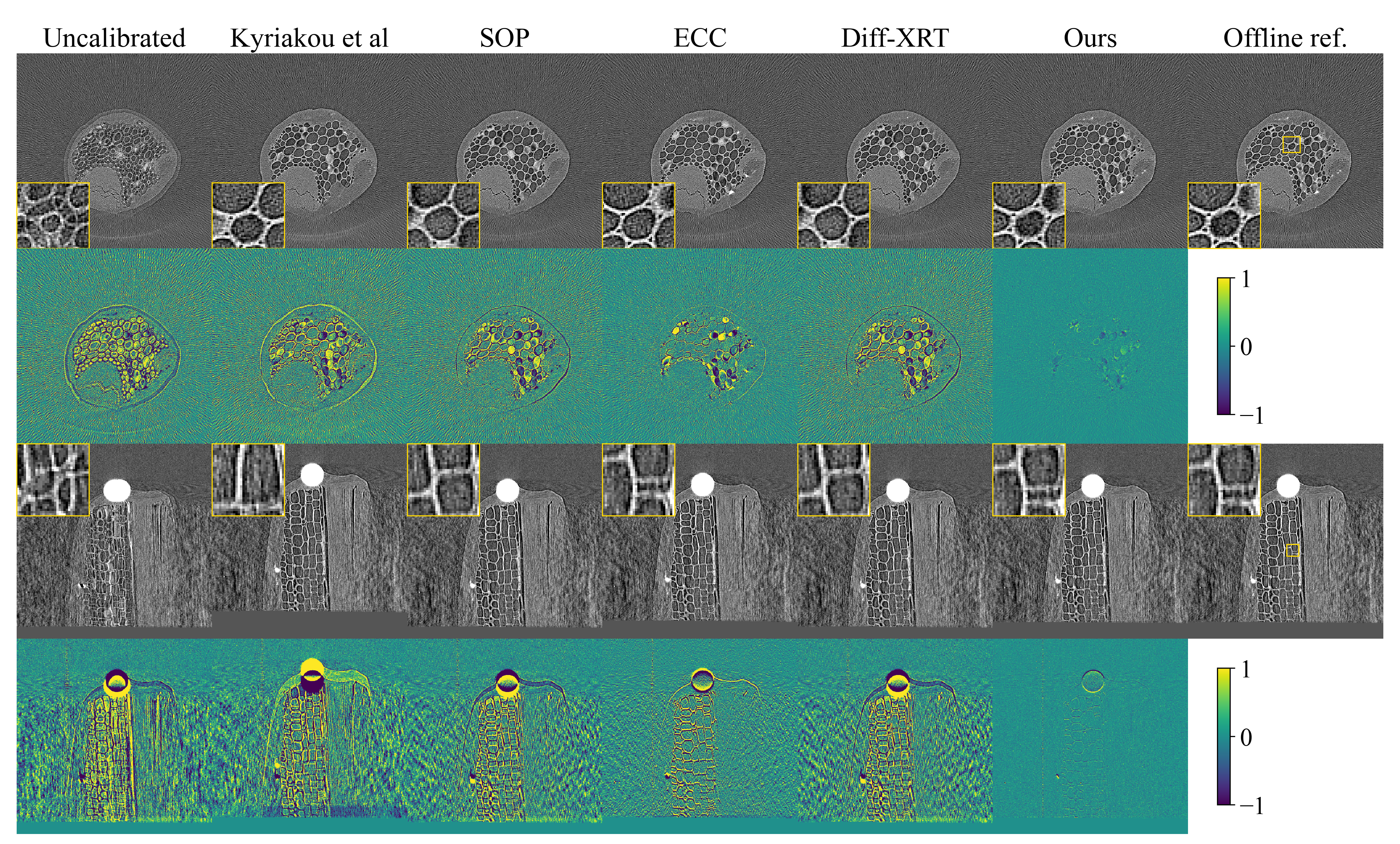}
\caption{Micro-CT reconstructions and signed difference maps from the offline reference. Columns: uncalibrated, Kyriakou, SOP, ECC, DIFF-XRT, Stage~2, and offline reference. Image/difference windows: $[-1,2]$/$[-1,1]$; insets enlarge the ROIs.}
\label{fig:microct-reconstructions}
\end{figure}

\begin{figure}[!t]
\centering
\includegraphics[width=\columnwidth]{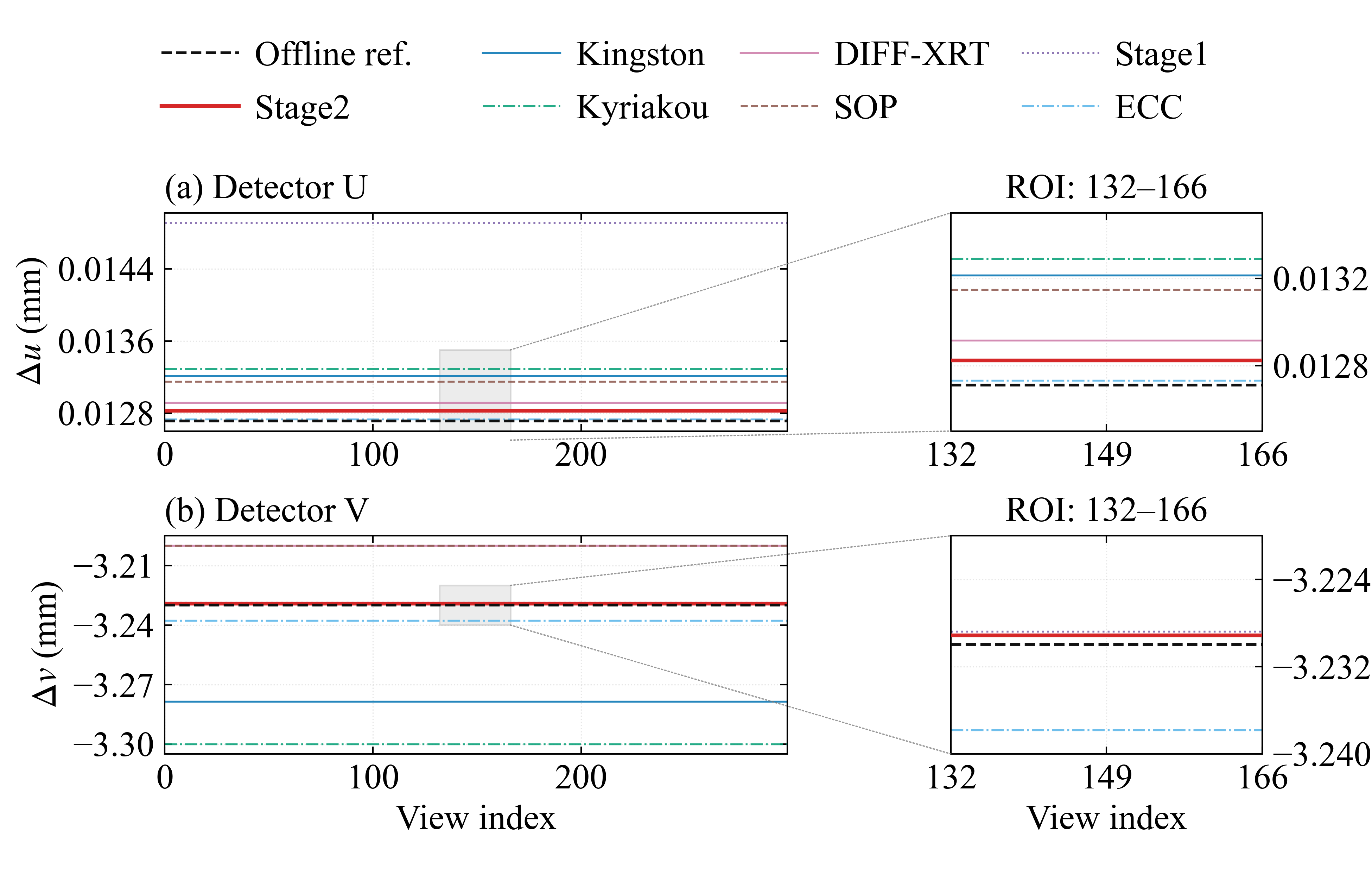}
\caption{Micro-CT detector U/V offsets $\Delta u$ and $\Delta v$ over 300 views, with views 132--166 enlarged. The reference is obtained by offline calibration.}
\label{fig:microct-geometry}
\end{figure}

\noindent\textit{Micro-CT:}
Stage~2 obtains the highest SSIM/PSNR (0.9729/44.82~dB) and lowest V RMSE (0.000835~mm), while ECC gives the lowest U RMSE. It exceeds ECC by 8.03~dB, reduces its V error by 89.3\%, and adds 9.48~dB over Stage~1. Despite ECC's best U estimate, its V error is 9.4 times that of Stage~2, illustrating the need for balanced component recovery. The reduced pore- and edge-aligned residuals agree with the U/V estimates in Figs.~\ref{fig:microct-reconstructions} and~\ref{fig:microct-geometry}. This experiment uses global U/V offsets, demonstrating the framework's applicability to a low-dimensional model with global U/V parameters.

\begin{table*}[!t]
\caption{Quantitative results on the three real systems relative to their offline references. All geometric RMSE values are in millimeters. Micro-CT and SuperO refine detector U/V only; ``--'' denotes an unestimated component or an unevaluated method. SOP estimates Micro-CT U only and fixes V at $-3.2$~mm. Best and second-best values for each system are bold and underlined.}
\label{tab:real-results}
\centering
\renewcommand{\arraystretch}{1.12}
\setlength{\tabcolsep}{2.5pt}
\resizebox{\textwidth}{!}{%
\begin{tabular}{lccccccccccccc}
\toprule
& \multicolumn{4}{c}{Micro-CT} & \multicolumn{4}{c}{SuperO} & \multicolumn{5}{c}{WB-CBCT} \\
\cmidrule(lr){2-5}\cmidrule(lr){6-9}\cmidrule(l){10-14}
Method
& SSIM $\uparrow$ & PSNR (dB) $\uparrow$ & $\mathrm{RMSE}_{\Delta u}\downarrow$ & $\mathrm{RMSE}_{\Delta v}\downarrow$
& SSIM $\uparrow$ & PSNR (dB) $\uparrow$ & $\mathrm{RMSE}_{\Delta u}\downarrow$ & $\mathrm{RMSE}_{\Delta v}\downarrow$
& SSIM $\uparrow$ & PSNR (dB) $\uparrow$ & $\mathrm{RMSE}_{\Delta u}\downarrow$ & $\mathrm{RMSE}_{\Delta v}\downarrow$ & $\mathrm{RMSE}_{\Delta s_z}\downarrow$ \\
\midrule
Uncalibrated
& 0.7481 & 34.08 & 0.012710 & 3.229978
& 0.9122 & 33.10 & 2.928 & 1.459
& 0.7829 & 26.87 & 3.646 & 9.045 & 12.694 \\
Kyriakou \cite{kyriakou2008}
& 0.7555 & 33.37 & 0.000579 & 0.070022
& 0.9437 & 33.69 & 0.432 & 2.498
& 0.7920 & 26.90 & 3.143 & 24.2867 & 5.103 \\
Kingston \cite{kingston2011}
& 0.7685 & 33.81 & 0.000503 & 0.048548
& 0.8791 & 29.52 & \underline{0.244} & 5.548
& 0.8191 & 28.45 & 3.387 & 10.925 & 4.734 \\
SOP \cite{meng2013}
& 0.7814 & 34.34 & 0.000438 & 0.029978
& -- & -- & -- & --
& -- & -- & -- & -- & -- \\
DIFF-XRT \cite{haouchat2026}
& 0.7824 & 34.35 & 0.000205 & 0.029984
& 0.9767 & \underline{42.52} & 0.533 & 0.959
& \underline{0.9237} & \underline{32.13} & \underline{1.637} & \underline{1.191} & \underline{1.774} \\
ECC \cite{aichert2015}
& \underline{0.8560} & \underline{36.79} & \textbf{0.000021} & 0.007812
& 0.9725 & 38.16 & 0.866 & 0.912
& 0.7148 & 27.27 & 9.293 & 7.894 & 12.826 \\
\midrule
Stage~1
& 0.7801 & 35.34 & 0.002199 & \underline{0.001214}
& \underline{0.9780} & 40.36 & 0.585 & \underline{0.782}
& 0.8316 & 28.03 & 5.715 & 11.131 & 10.496 \\
\textbf{Stage~2 (ours)}
& \textbf{0.9729} & \textbf{44.82} & \underline{0.000113} & \textbf{0.000835}
& \textbf{0.9984} & \textbf{52.38} & \textbf{0.087} & \textbf{0.256}
& \textbf{0.9719} & \textbf{36.65} & \textbf{0.921} & \textbf{0.410} & \textbf{0.562} \\
\bottomrule
\end{tabular}%
}
\end{table*}

\begin{figure}[!t]
\centering
\includegraphics[width=\columnwidth]{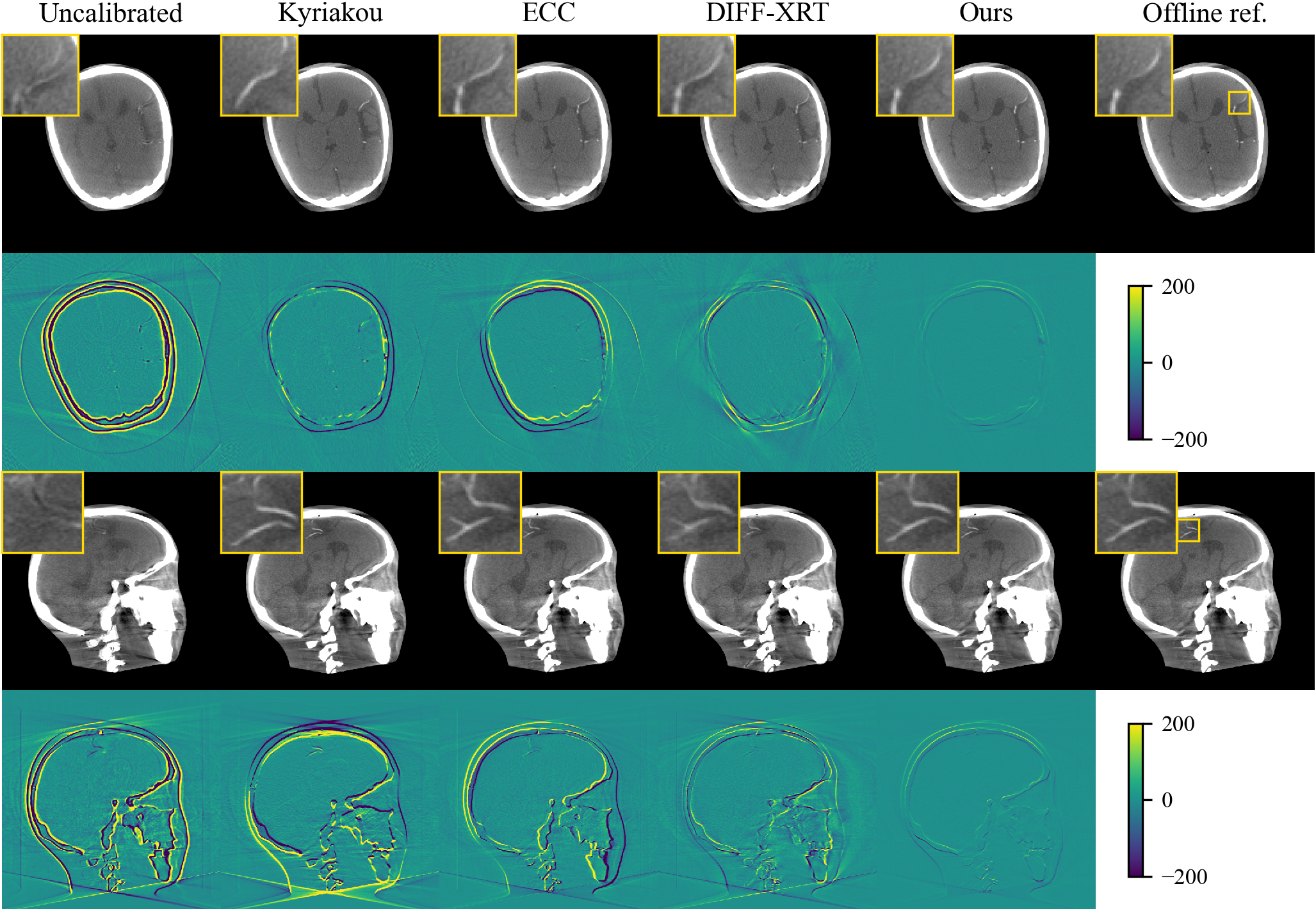}
\caption{SuperO axial/sagittal reconstructions and signed difference maps from the offline steel-ball calibration reference~\cite{li2010calibration}. Image/difference windows: $[-160,240]$/$[-200,200]$~HU.}
\label{fig:supero-reconstructions}
\end{figure}

\begin{figure}[!t]
\centering
\includegraphics[width=\columnwidth]{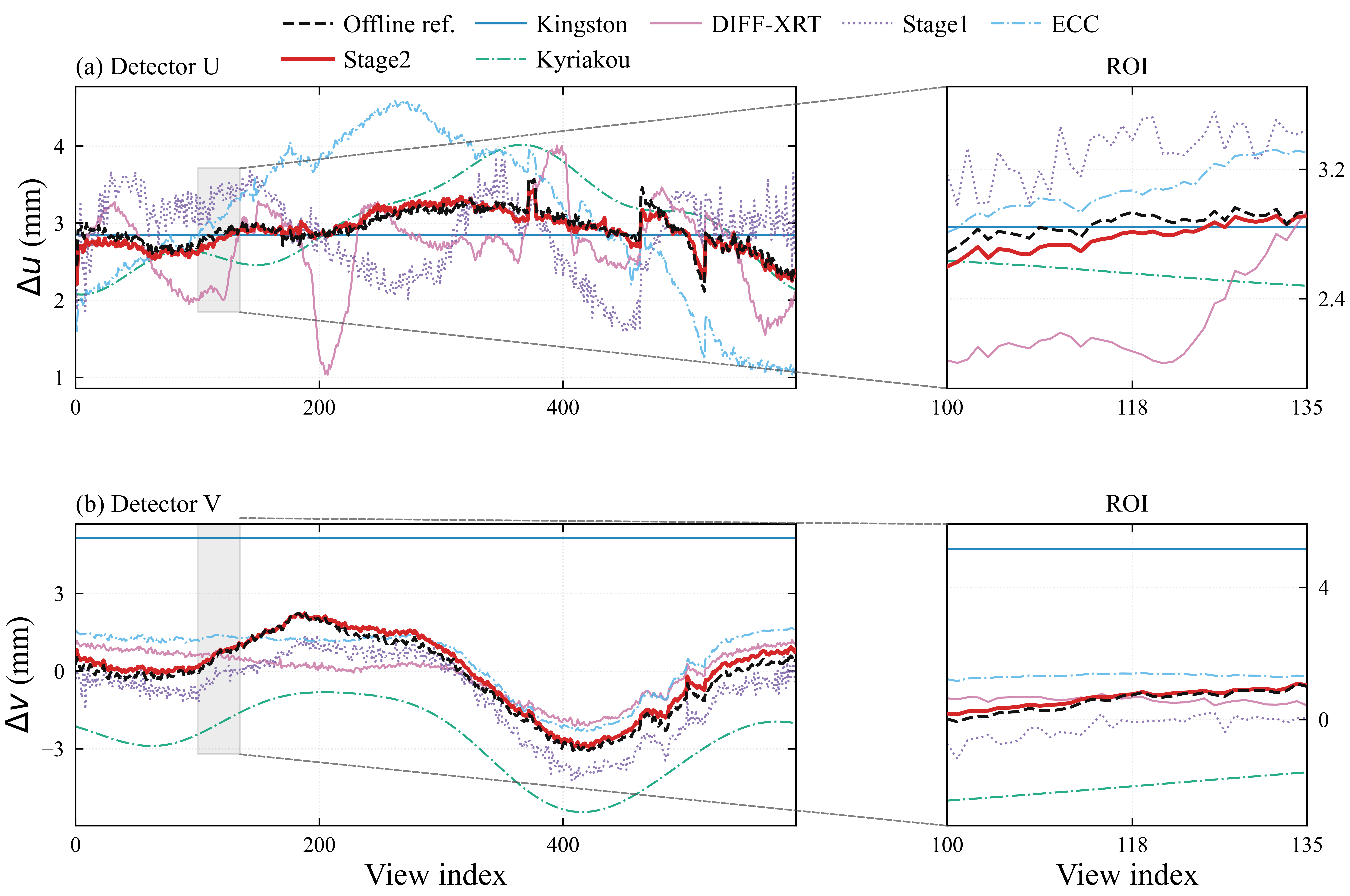}
\caption{SuperO detector U/V offsets $\Delta u$ and $\Delta v$ over 592 views, with views 100--135 enlarged. The reference is obtained by offline calibration.}
\label{fig:supero-geometry}
\end{figure}

\noindent\textit{SuperO:}
Stage~2 achieves the highest SSIM/PSNR (0.9984/52.38~dB) and lowest U/V RMSE (0.087/0.256~mm) relative to the offline reference. It exceeds DIFF-XRT by 9.86~dB and reduces its U/V errors by 83.7\%/73.3\%; refinement over Stage~1 adds 12.02~dB. Stage~1 already gives strong image agreement (0.9780/40.36~dB) but retains U/V errors of 0.585/0.782~mm. Stage~2 improves both components through the view-specific geometry updates in Fig.~\ref{fig:method-landscape}(b), accompanied by closer reference trajectories and suppressed skull-boundary residuals in Figs.~\ref{fig:supero-reconstructions} and~\ref{fig:supero-geometry}.

\noindent\textit{WB-CBCT:}
WB-CBCT is the most demanding real-data case because detector U/V and source Z vary jointly. Stage~2 achieves the highest reported SSIM/PSNR (0.9719/36.65~dB) and lowest U/V/source Z RMSE (0.921/0.410/0.562~mm). Compared with DIFF-XRT, SSIM increases by 0.0482 and PSNR by 4.52~dB, while the three geometric errors decrease by 43.7\%/65.6\%/68.3\%. Stage~1 increases PSNR over the uncalibrated case but does not improve every component: its U/V/source Z errors are 5.715/11.131/10.496~mm. Stage~2 subsequently reduces them by 83.9\%/96.3\%/94.6\%, with the largest corrections in V and source Z. This behavior supports entropy minimization as a coarse initialization step rather than a final calibration criterion.

\begin{figure}[!t]
\centering
\includegraphics[width=\columnwidth]{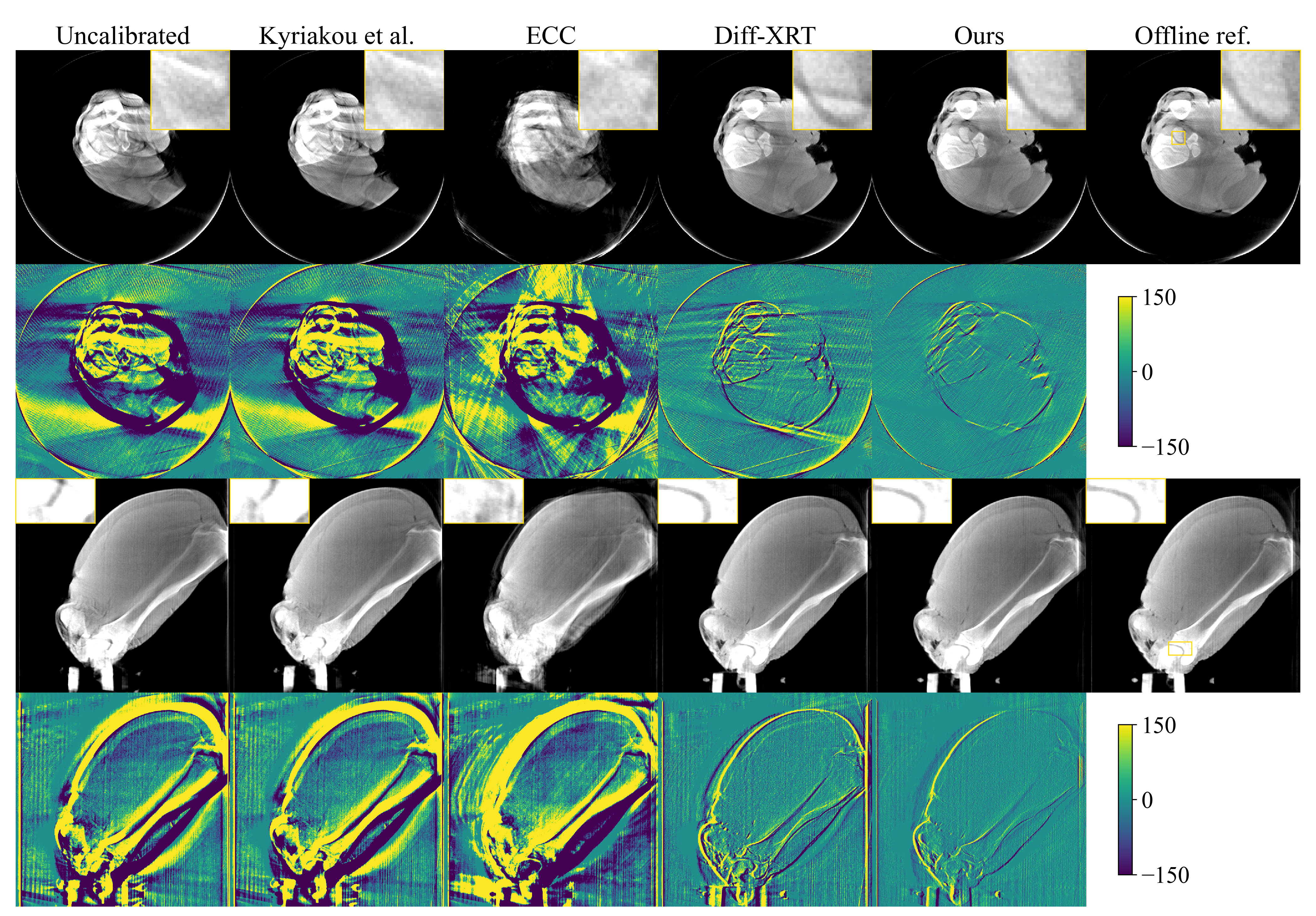}
\caption{WB-CBCT axial/sagittal reconstructions and signed difference maps from the offline reference. Image/difference windows: $[-600,600]$/$[-150,150]$~HU.}
\label{fig:wbcbct-reconstructions}
\end{figure}

\begin{figure}[!t]
\centering
\includegraphics[width=\columnwidth]{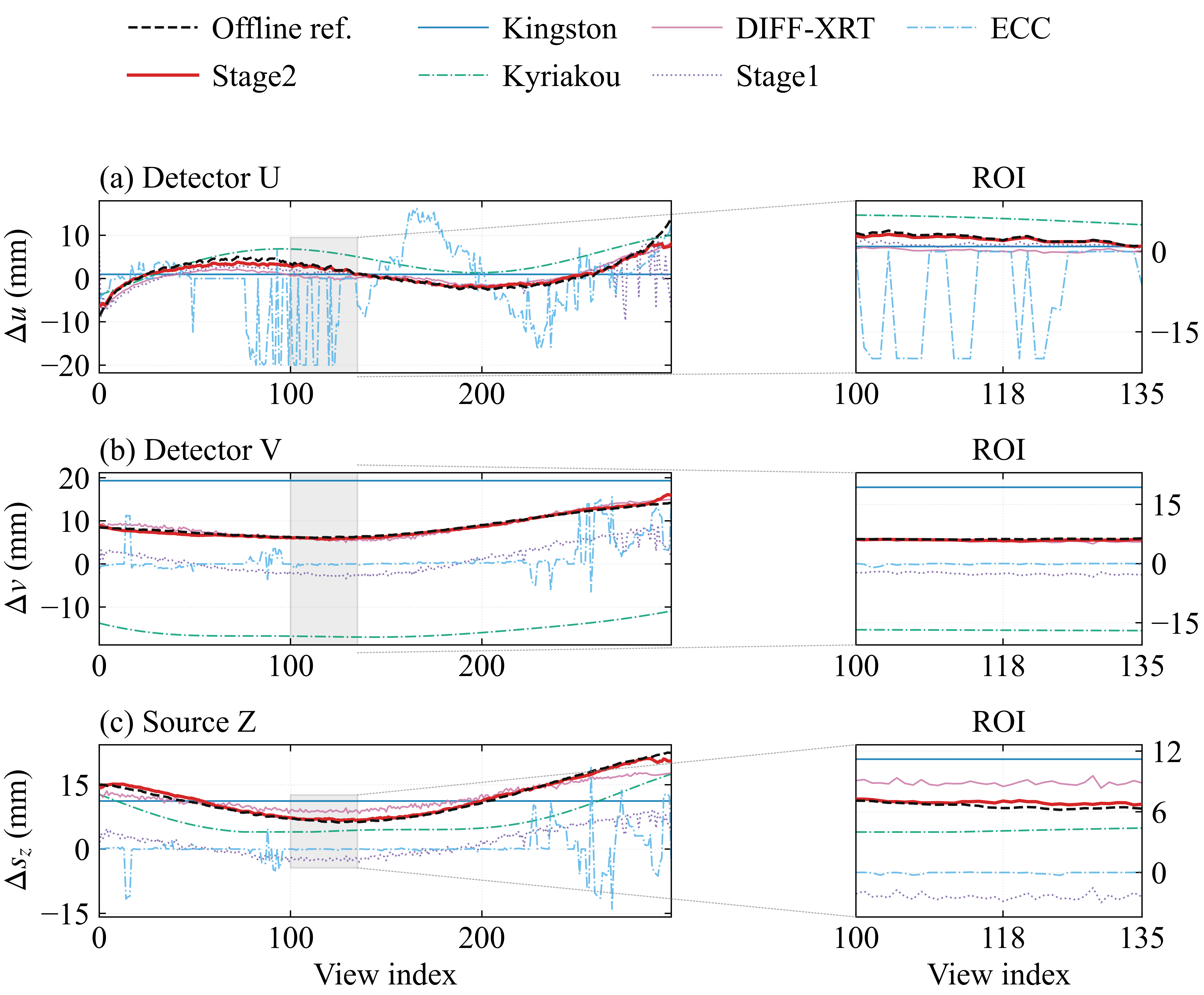}
\caption{WB-CBCT detector U/V and source Z offsets $\Delta u$, $\Delta v$, and $\Delta s_z$. The reference is obtained by offline calibration.}
\label{fig:wbcbct-geometry}
\end{figure}

Stage~2 reduces the prominent bone-boundary residuals and better preserves the enlarged cortical contours in Fig.~\ref{fig:wbcbct-reconstructions}. Its trajectories track the offline reference more closely, whereas ECC fluctuates strongly and Stage~1 retains large component-wise biases (Fig.~\ref{fig:wbcbct-geometry}). The remaining view-wise deviations despite the lower aggregate RMSE indicate that refinement improves the dominant trajectory trend without eliminating all local mismatch.

Across the three systems, Stage~2 gives the highest SSIM and PSNR and lowest error for every evaluated component except Micro-CT U, where it ranks second to ECC. Together, these results support the common scan-specific strategy in Fig.~\ref{fig:method-landscape}(a), using global offsets for Micro-CT and view-specific geometry parameters for SuperO and WB-CBCT. The nonuniform Stage~1 errors support entropy minimization followed by SNSF refinement. Because offline references are estimates, the real-data results establish improved reference agreement rather than exact physical trajectory recovery.

\subsection{Ablation Analysis}
\label{sec:ablation-results}

\begin{figure}[!t]
\centering
\includegraphics[width=\columnwidth]{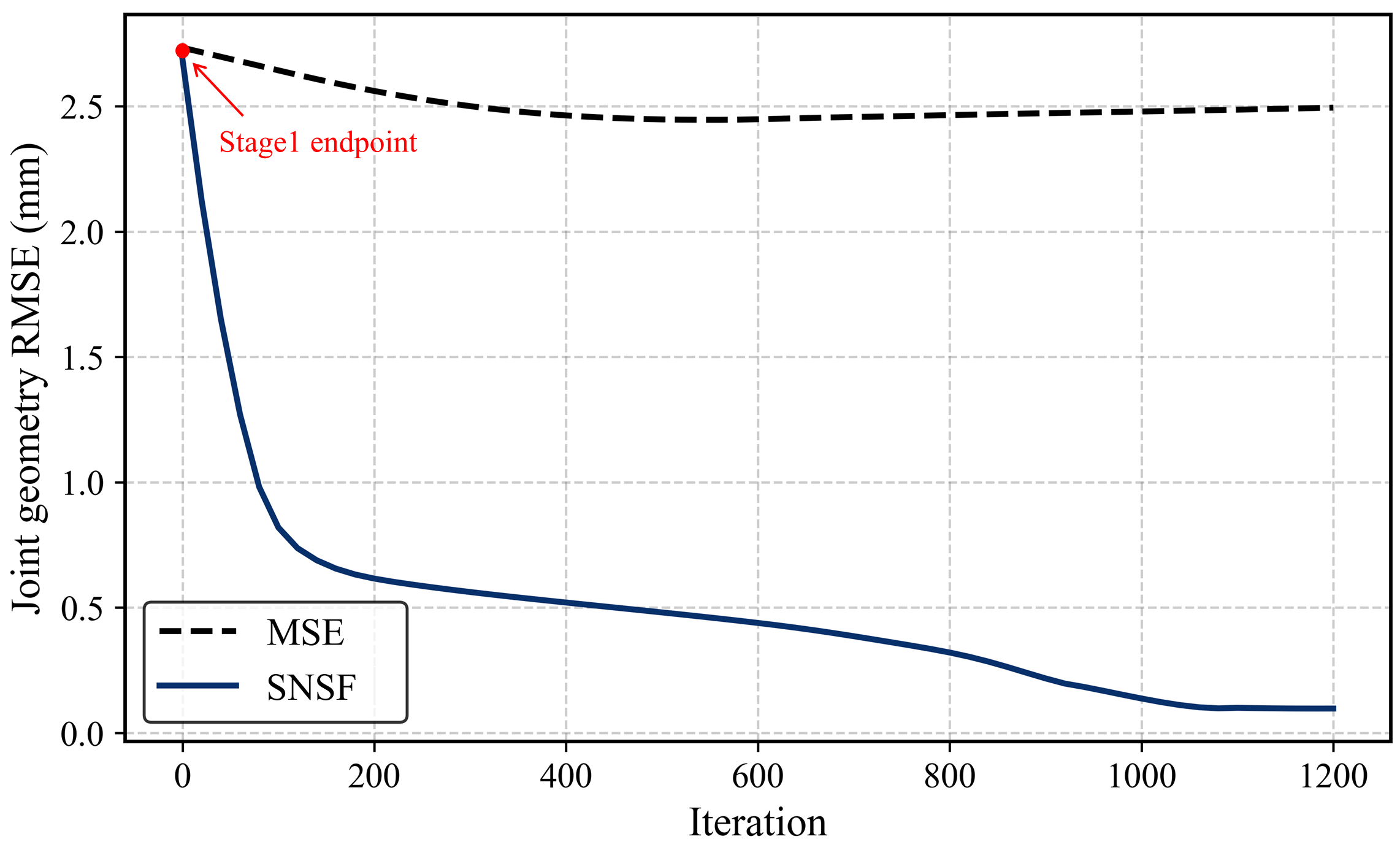}
\caption{Objective ablation from the same Stage~1 endpoint. SNSF recovers the simulated geometry, whereas pixelwise projection MSE remains near the initialization error.}
\label{fig:ablation-objective}
\end{figure}

The objective ablation in Fig.~\ref{fig:ablation-objective} separately tests the projection-fidelity choice, keeping the entropy minimization fixed. Both variants start from the same Stage~1 endpoint and use the same reconstruction schedule. SNSF reduces joint geometry RMSE from 2.732 to 0.097~mm, whereas pixelwise projection MSE ends at 2.494~mm. This contrast is consistent with geometry--volume compensation in Theorem~\ref{thm:compensation}: pixelwise projection fidelity retains substantial geometry error, while SNSF refinement supports more accurate recovery in this experiment.

\begin{figure}[!t]
\centering
\includegraphics[width=\columnwidth]{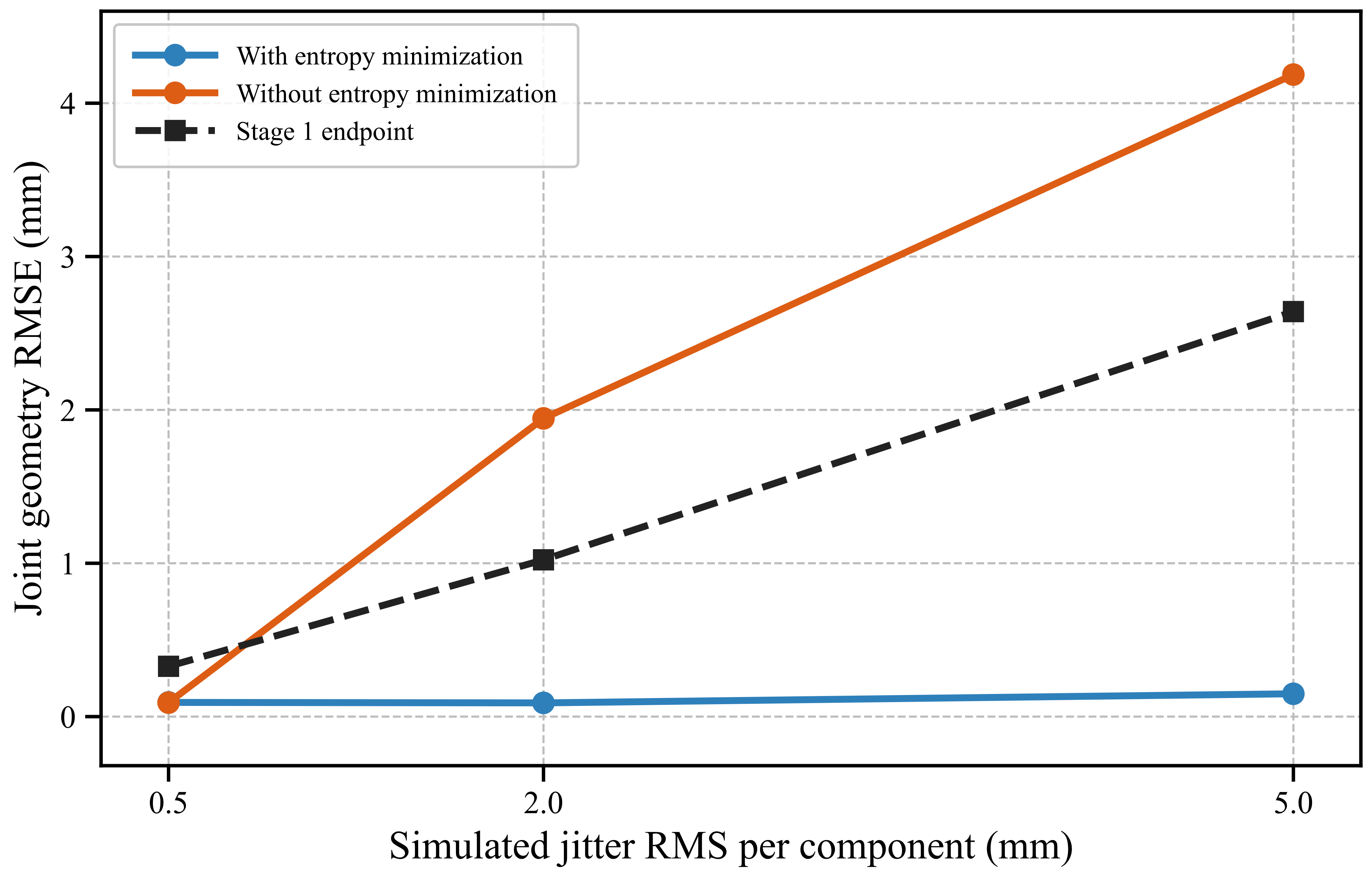}
\caption{Empirical assessment of the capture range of SNSF refinement with and without entropy minimization at the tested jitter levels. Curves show final joint geometry RMSE and the Stage~1 endpoint.}
\label{fig:ablation-capture-range}
\end{figure}

Fig.~\ref{fig:ablation-capture-range} empirically probes the capture range by keeping SNSF fixed and varying whether Stage~1 entropy minimization is used. At 0.5~mm jitter, both variants reach about 0.09~mm RMSE; initialized refinement reaches 0.1~mm RMSE in 85 Stage~2 iterations versus 185 without initialization. At 2 and 5~mm jitter, direct SNSF refinement ends at 1.945 and 4.187~mm. Entropy minimization reduces these errors to 1.022 and 2.641~mm, enabling SNSF refinement to reach 0.090 and 0.149~mm. The reconstructions and difference maps for the 5-mm case appear in Fig.~\ref{fig:method-landscape}(c): A--B restores coarse structure, B--D refines the remaining error, and C retains visible boundary residuals without Stage~1. B still requires SNSF refinement; the final D--C contrast shows the benefit of entropy minimization. These results support a wider empirical capture range with entropy minimization.

\subsection{Local-Sensitivity Analysis}
\label{sec:sensitivity-results}

\begin{figure}[!t]
\centering
\includegraphics[width=\columnwidth]{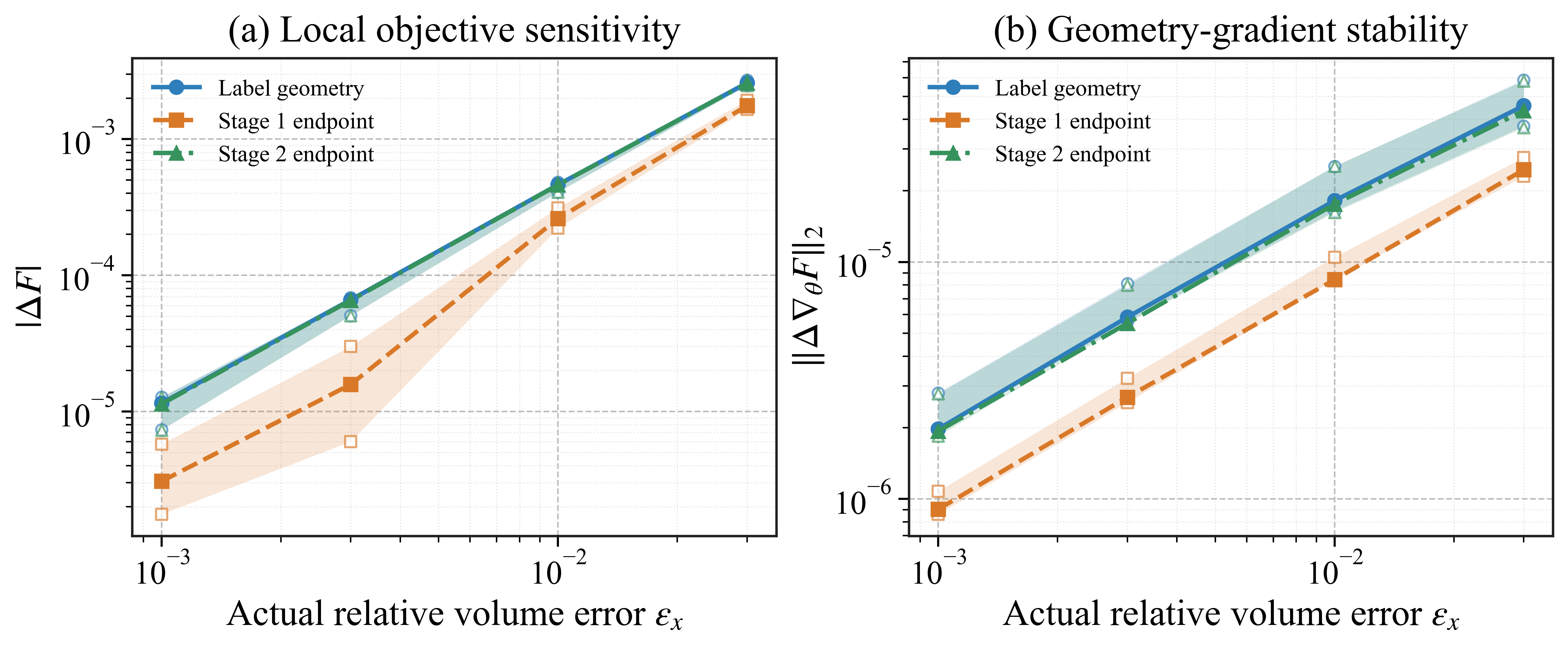}
\caption{Local volume sensitivity at the ground-truth geometry and the Stage~1/Stage~2 endpoints. Open markers show individual directions; filled markers show three-direction medians, and shaded bands span their minimum--maximum values. Both axes are logarithmic.}
\label{fig:local-sensitivity}
\end{figure}

Fig.~\ref{fig:local-sensitivity} evaluates the local sensitivity at the ground-truth geometry and both algorithm endpoints over relative volume errors of 0.1\%--3\%. In this order, log--log fits to the three-direction medians give objective slopes of 1.595, 1.919, and 1.598 ($R^2\geq0.9935$), and partial geometry-gradient slopes of 0.926, 0.968, and 0.921 ($R^2\geq0.9987$). The ground-truth and Stage~2 curves nearly overlap. Across all three work points, the superlinear objective variation and near-linear gradient variation validate the local behavior predicted by Eqs.~\eqref{eq:local-flatness} and~\eqref{eq:geometry-gradient-stability} under the tested perturbation conditions.

\section{Discussion}
\label{sec:discussion}

The experiments support the three motivations in Fig.~\ref{fig:method-landscape}: phantom-free online calibration, view-specific geometry modeling when needed, and coarse-to-fine geometry recovery. The same two-stage objectives improve reconstruction and reference agreement across the tested scanner configurations, using a low-dimensional model with global U/V parameters for Micro-CT and a view-specific model for SuperO and WB-CBCT. As shown in Fig.~\ref{fig:differential-projector}, entropy minimization supplies a coarse estimate through differentiable FDK, while SNSF refinement updates geometry through differentiable forward projection with inexact OS-SART reconstruction.

The two ablations test distinct choices. Replacing SNSF with pixelwise projection MSE after the same entropy minimization leaves substantial geometry error, whereas removing entropy minimization limits the empirical capture range of direct SNSF refinement under the tested jitter levels. Signed directional discrepancies and band normalization improve SNSF refinement in the former comparison; entropy minimization supports recovery at tested jitter levels where direct SNSF refinement fails in the latter. The three-work-point sensitivity experiment verifies the predicted superlinear objective variation and near-linear partial-gradient response under controlled volume perturbations, linking the local theory to both optimization stages.

Several limitations remain. The simulation uses one object and each real-data evaluation uses one scan and broader studies are needed to separate object dependence, noise sensitivity, and scanner variability. The real-data references are offline calibration estimates rather than physical ground truth, so the reported geometric errors measure reference agreement. In addition, unmodeled scatter, truncation, deformation, and source or detector effects can be confounded with geometry. Future work should evaluate repeated scans and stronger model mismatch.

\section{Conclusion}
\label{sec:conclusion}

We presented a projection-only, phantom-free, coarse-to-fine CBCT geometric self-calibration method combining image-domain entropy minimization with OS-SART reconstruction and SNSF refinement through inexact bilevel optimization inspired by PBGD-Free. Entropy minimization provides a coarse estimate for subsequent SNSF refinement, while SNSF refinement compares signed, RMS-normalized directional Shearlet discrepancies to address geometry--volume compensation. The local analysis identifies compensation, flatness, and gradient-stability conditions, with ablations and three-work-point sensitivity experiments validating the corresponding behavior under the tested conditions. Across simulated, Micro-CT, SuperO, and WB-CBCT data, the method improves reconstruction fidelity and agreement with the corresponding reference geometries.

\bibliographystyle{IEEEtran}
\bibliography{refs}

\end{document}